\documentclass[11pt,a4paper]{article}
\usepackage{authblk}%authors package
\usepackage[left=3cm,right=3cm,top=3cm,bottom=3cm]{geometry} % page settings
\usepackage{amsmath,amsthm,amssymb,epsfig,latexsym,color} % provides many mathematical environments & tools
\usepackage{indentfirst}
\usepackage{lipsum}

\usepackage[
    backend=bibtex, %backend tells biblatex what you will be using to process the bibliography file
    natbib=true,
    style=phys,
    biblabel=brackets,
    pageranges=false,
   minalphanames=3,
   maxalphanames=4,
    citestyle=alphabetic,
    sorting=anyt,
    giveninits=true,
    abbreviate=true,
    doi=false,
    url=false,
    isbn=false,
    block=space,
    backref=false,%cit on pag x
    backrefstyle=two,
]{biblatex}

\DeclareFieldFormat{titlecase}{#1}

\DeclareFieldFormat{bibentrysetcount}{\mkbibparens{\mknumalph{#1}}}
\DeclareFieldFormat{labelalphawidth}{\mkbibbrackets{#1}}
\DeclareFieldFormat{shorthandwidth}{\mkbibbrackets{#1}}

\defbibenvironment{bibliography}
  {\list
     {\printtext[labelalphawidth]{%
        \printfield{labelprefix}%
        \printfield{labelalpha}%
        \printfield{extraalpha}}}
     {\setlength{\labelwidth}{\labelalphawidth}%
      \setlength{\leftmargin}{\labelwidth}%
      \setlength{\labelsep}{\biblabelsep}%
      \addtolength{\leftmargin}{\labelsep}%
      \setlength{\itemsep}{\bibitemsep}%
      \setlength{\parsep}{\bibparsep}}%
      }
  {\endlist}
  {\item}

\usepackage{caption}%subfigures
\usepackage{subcaption}%subfigures

\usepackage{tikz}
    \usetikzlibrary{decorations.pathreplacing}
    \usetikzlibrary{shapes.geometric}
    \usetikzlibrary{plotmarks}
    \usetikzlibrary{calc}
    \usetikzlibrary{fadings}
\usepackage{pgfplots}
\usepgfplotslibrary{colormaps}
\usepgfplotslibrary{patchplots}

\newcommand{\bra}[1]{\langle #1|}
\newcommand{\ket}[1]{|#1\rangle}
\tikzset{dot/.style={circle,fill,inner sep=1.3pt},
         wall/.style={rectangle,fill,inner sep=1.8pt}}

\pgfplotsset{
	compat=newest
}

\usepackage[bookmarks=true,colorlinks,linkcolor=blue,urlcolor=blue,citecolor=blue,breaklinks]{hyperref}

\newcommand{\so}{{\scriptscriptstyle \rm I}}
\newcommand{\st}{{\scriptscriptstyle \rm I\hspace{-1pt}I}}

\newcommand{\rank}{\mathop{\rm rank}}

\newcommand{\tr}{\mathop{\rm tr}}
\newcommand{\diag}{\mathop{\rm diag}}

\newcommand\CC{\mathbb C}

\newcommand{\mA}{\mathcal{A}}
\newcommand{\mB}{\mathcal{B}}
\newcommand{\mC}{\mathcal{C}}
\newcommand{\mD}{\mathcal{D}}

\newcommand{\ben}{\begin{eqnarray}}
\newcommand{\een}{\end{eqnarray}}

\newcommand{\be}{\begin{equation}}
\newcommand{\ee}{\end{equation}}

\newtheorem{remark}{Remark}[section]
\newtheorem{lemma}{Lemma}[section]
\newtheorem{theorem}{Theorem}[section]

\newtheorem{prop}{Proposition}[section]
\newtheorem{cor}{Corollary}[section]

\newtheorem*{notation}{Notation}
\newtheorem{example}{Example}[section]
\def\<{\langle}
\def\>{\rangle}

\numberwithin{equation}{section}

\begin{document}

\date{}

\title{Six vertex model with a general integrable reflecting end from modified algebraic Bethe ansatz}

\author[1]{Samuel Belliard \thanks{samuel.belliard@univ-tours.fr}}
\author[2]{Rodrigo A. Pimenta \thanks{rodrigo.pimenta@ufrgs.br}}

\affil[1]{Institut Denis-Poisson, Universit\'e de Tours, Universit\'e d'Orl\'eans, Parc de Grammont, 37200 Tours, France}
\affil[2]{Instituto de F\'isica - Universidade Federal do Rio Grande do Sul, Porto Alegre, 91501-970, Brasil}

\maketitle

\begin{abstract}
We consider the partition function of the rational six vertex model on the rectangular lattice with the
following boundaries: a general integrable reflecting end on the right, a rank one dual reflection matrix
on the left, and states built from the eigenvectors of the reflection matrix on the bottom and top edges.
Using the modified algebraic Bethe ansatz, we show that the partition function satisfies a homogeneous
linear system, whose solution is given in terms of determinants. Different choices of basis lead to a
representation of Kostov type and to determinants of Tsuchiya and modified Tsuchiya type.
\end{abstract}

\section{Introduction}

The solution of the six vertex model with fixed boundary conditions is a landmark
in integrable Statistical Mechanics \cite{Korepin1982,Izergin1987}. The partition function
of the model with domain wall boundary conditions was expressed in a compact determinant formula
\cite{Korepin1982,Izergin1987}, which depends on the rapidities that parametrize the Boltzmann weights
associated with each vertex of the square lattice. The solution was obtained \cite{Izergin1987} by
solving a recurrence relation satisfied by the partition function \cite{Korepin1982}.

Since these pioneering papers, the subject has been thoroughly investigated. One can mention, for
example, the study of the thermodynamic limit \cite{Korepin2000,Bleher2006} and of limit shapes
\cite{ColomoPronko2010}, the connections with integrable combinatorics
\cite{Kuperberg1996,BFK17}, and the generalizations to the rectangular lattice \cite{Foda2012} and to
other types of walls \cite{Tsuchiya1998,FoZa16}.

The generalization to a reflecting wall \cite{Tsuchiya1998} is the most relevant for this work. This
type of boundary condition is connected to $K$-matrices, solutions of the reflection equation
\cite{Cherednik1984,Skly88}. Similarly to the domain wall case, the partition function is expressed in
terms of a determinant \cite{Tsuchiya1998}. Partial domain wall partition functions with a reflecting
end were considered in \cite{FoZa16}, and the connection with the reflection equation on a triangular
grid was studied in \cite{BFK17}. 

Here we consider the rational six vertex model on the $n\times 2m$ rectangular lattice with a general
integrable reflecting end, given by the most general solution $K^-(u)$ of the reflection equation, and
fixed walls on the remaining three sides.  In the language of the quantum inverse scattering method,
this partition function is given by the expectation value of a string of modified creation operators,
which arise in the context of the modified algebraic Bethe ansatz (see for instance
\cite{BP16,BPS21} and references therein). The wall states on the top and bottom
of the lattice are built from the eigenvectors of $K^-(u)$, while the left wall is associated with a
rank-one dual matrix $K^+(u)$. We show that the partition function satisfies a homogeneous system of
linear equations, which follows directly from the (modified) triangular representation theory of the
reflection algebra via certain off-shell relations. The system admits non-trivial solutions for any
$m$ and $n$ for one choice of the bottom wall, while for the other choice it does so only if $n\leq m$;
otherwise the partition function vanishes. The solution is expressed in terms of minors of the matrix
of the linear system, and different choices of basis lead to equivalent determinant representations \cite{Minin2023}:
a representation of Kostov type \cite{Kostov2012a,Kostov2012b}, a determinant of
Tsuchiya type \cite{Tsuchiya1998} and a modified Tsuchiya determinant, which is one of the main results of this paper.

The present work extends previous results on the modified rational six vertex model on the
rectangular lattice \cite{BPS2024,CoBe2025}. In \cite{BPS2024}, boundary conditions generalizing the
domain wall ones were considered and the partition function was shown to be given by a modified
Izergin determinant, using the quantum inverse scattering method and linear algebra. A new
representation, combining a modified Izergin determinant with a Vandermonde determinant, was
obtained in \cite{CoBe2025}, which allowed the study of the homogeneous and thermodynamic limits. The generalized domain wall partition functions of [BPS24] were also used to derive factorized
partition functions on triangular and trapezoid domains, as well as determinant representations of
emptiness formation probabilities \cite{Mot24}.

Let us recall that the partition function of the six vertex model with domain wall boundary conditions
was shown to solve a system of functional equations \cite{Galleas2010}, extended to the case of a reflecting end in \cite{Galleas2014},
as well as a system of algebraic equations \cite{Minin2023}. In the latter, different choices of a
polynomial basis lead to the Izergin--Korepin and Kostov determinants, a feature also present in our
approach.

The linear system approach was recently introduced in the computation of scalar products between
on-shell and off-shell Bethe states \cite{BS19}. Its effectiveness has been demonstrated in the
computation of on-shell/off-shell scalar products of Bethe states in the closed XYZ chain \cite{SZZ20}, in the open XXZ chain with general integrable boundaries \cite{BPS21}, and for obtaining new expressions for q-Racah polynomials \cite{BaPi25}.

This paper is organized as follows. In Section~\ref{secQISM}, the basic objects of the quantum inverse
scattering method with open boundaries are recalled. In Section~\ref{secPF}, the partition function on the
$n\times 2m$ rectangular lattice is defined, and the boundary conditions considered in this work are
specified. In Section~\ref{secMO}, the modified operators are introduced and their actions on the wall
states are derived. In Section~\ref{secLS}, these actions are used to obtain a homogeneous linear system
for the partition function, and its solution is constructed. The solution is first expressed in terms of
minors, and different choices of basis lead to a representation of Kostov type and to determinants of
Tsuchiya and modified Tsuchiya type. These determinants are further expanded as sums over partitions,
and the normalization is fixed, leading to the main results, given in Theorems~\ref{thmplus}
and~\ref{thmminus}. Conclusions and perspectives are presented in Section~\ref{secConc}.

\vspace{1cm}
\begin{notation}
In this paper, we adopt a shorthand notation for sets of variables and products over them. A set of $m$ variables $u_j$ is denoted by $\bar u = \{u_1,\dots,u_m\}$ or $\tilde u = \{u_1,\dots,u_{m+1}\}$. The cardinality of the sets is usually implicit but noted as $\# \bar u=m$ when necessary. The removal of the $i$-th element of the set
$\bar u$ is denoted $\bar u_i=\bar u \backslash u_i$. For the product of
a two variable function $g(u,v)$ over the set $\bar u$ we use,
\ben\label{nota1}
g(z,\bar u) = \prod_{x\in \bar u}g(z,x),\quad
g(\bar u,z) = \prod_{x\in \bar u}g(x,z),\quad
g(\bar u,\bar v) = \prod_{x\in \bar u,y\in \bar v}g(x,y)\,.
\een
We will also use such notation for the product of commuting operators
\ben\label{nota1o}
B(\bar u)= \prod_{x\in \bar u} B(x).
\een
To identify multivariable function dependency if no product is involved, one uses a vertical bar, {\it e.g.},
\ben
s(u|\bar u) = s(u|{u_1,\dots,u_{m}})\,,\quad r(\bar u| \bar v) = r(u_1,\dots, u_m|v_1,\dots,v_n).
\een
The variable
\be\label{bigU}
U(u)=u(u+c),\quad c\,\, \text{constant}.
\ee
will be used throughout the manuscript.
\end{notation}

\section{QISM formalism}\label{secQISM}

Let us recall the basic framework of the quantum inverse scattering 
method (see \textit{e.g.} \cite{Takhtadzhan1979,KBI,S22})  for system with open boundary conditions \cite{Skly88}.

The basic building block of the formalism is the rational $R$-matrix
acting on $V_a\otimes V_b$ with $V_j=\CC^2$
\ben\label{R}
R_{ab}(u) = \frac{u}{c} +\, { P}_{ab} \,
\een 
where $ P_{ab}=\sum_{i,j=1}^2 e_{ij}\otimes e_{ji}$ is the permutation matrix. It is a solution
of the Yang-Baxter equation
\ben
R_{ab}(u-v)R_{ac}(u-w)R_{bc}(v-w)=R_{bc}(v-w)R_{ac}(u-w)R_{ab}(u-v)
\een 
which acts on $V_a\otimes V_b \otimes V_c$.
The $R$-matrix (\ref{R}) satisfies 
\ben\label{symQQ}
[R_{ab}(u),Q_aQ_b]=0
\een
for any $Q$ in $GL(2)$.

The second fundamental object is the $K^-$-matrix,
which acts on the auxiliary vector space $\CC^2$, given by
\be\label{Kmexp}
 K^{-}(u)=p+uM^-
\ee
where $p$ is a free parameter and $M^-$ is a traceless matrix, whose entries are denoted by
\be
M^-=\left(\begin{array}{cc} m_{11} & m_{12}\\ m_{21} & -m_{11}\end{array}\right),\qquad m_{21}\neq0.
\ee
It is
the most general scalar solution of the reflection equation
\be\label{eq:re}
R_{ab}(u-v)K^-_{a}(u)R_{ab}(u+v)K^-_{b}(v)=K^-_{b}(v)R_{ab}(u+v)K^-_{a}(u)R_{ab}(u-v)\,.
\ee
Associated with $K^-$ is the dual $K^+$-matrix
\be\label{kplus}
K^{+}(u)=q+(u+c)M^+
\ee
where $q$ is another free parameter and $\tr(M^+)=0$. It solves the dual reflection equation
\ben\label{eq:dre}
&&R_{ab}(-u+v)(K^+_{a}(u))^{t_a}R_{ab}(-u-v-2c)(K^+_{b}(v))^{t_b}\nonumber\\&&\qquad=
(K^+_{b}(v))^{t_b}R_{ab}(-u-v-2c)(K^+_{a}(u))^{t_a}R_{ab}(-u+v)
\een
with $t_a$ denoting the transposition in the space $V_a$.

From ordered products of the $R$-matrix (\ref{R}) we can construct monodromy matrices
\ben\label{T}
&&T_{a}(u|\bar v) = R_{ab_1}(u-v_{1}) \cdots R_{ab_n}(u-v_{n})=
\left(\begin{array}{c c}
       t_{11}(u) & t_{12}(u)\\
       t_{21}(u) & t_{22}(u)
      \end{array}
\right)_a, \\\label{Th}
&& \hat T_{a}(u|\bar v) = R_{ab_n}(u+v_{n}) \cdots R_{ab_1}(u+v_{1})
=
\left(\begin{array}{c c}
      \hat t_{11}(u) & \hat t_{12}(u)\\
      \hat t_{21}(u) & \hat t_{22}(u)
      \end{array}
\right)_a
\een
which act on $V_a\otimes_{j=1}^n V_{b_j}$ and satisfy the RTT relation. In addition,
one defines the so-called double-row monodromy matrix
\be
K_a(u|\bar v)=T_a(u|\bar v)K_a^{-}(u)\hat T_a(u|\bar v)
=
\left(\begin{array}{c c}
       \mA(u) & \mB(u)\\
       \mC(u) & \mD(u)+\frac{c}{2u+c}\mA(u)
      \end{array}
\right)_a\;,
\label{eqB}
\ee
whose entries satisfy commutation relations thanks to the reflection algebra \footnote{For simplicity, we omit the $\bar v$ dependence on the single $\{t_{ij}(u),\hat t_{ij}(u)\}$ and on the double-row operators $\{\mA(u),\mB(u),\mC(u),\mD(u)\}$. This dependence will be made explicit when needed.}. In particular,
\ben
\mA(u)\mB(v)&=& f(u,v)\mB(v)\mA(u) + g(u,v)\mB(u)\mA(v) + w(u,v)\mB(u)\mD(v)\;, \label{ExchAB}\\
\mD(u)\mB(v)&=& h(u,v)\mB(v) \mD(u) +k(u,v)\mB(u)\mD(v)+ n(u,v)\mB(u)\mA(v)\;,\label{ExchDB}\\
\mB(u)\mB(v)&=& \mB(v)\mB(u)\;, \label{ExchBB}
\een
where,
\begin{alignat}{2}
&f(u,v)= \frac{(u-v-c)(u+v)}{(u-v)(u+v+c)}\ ,\qquad &&  h(u,v)= \frac{(u-v+c)(u+v+2c)}{(u-v)(u+v+c)} \,,\nonumber\\
&w(u,v)= \frac{-c}{(u+v+c)}\ , && g(u,v)= \frac{2cv}{(2v+c)(u-v)} \,, \label{eq:fg} \\
&k(u,v)= \frac{-2c(u+c)}{(u-v)(2u+c)}\ ,&&
n(u,v)= \frac{4vc(u+c)}{(u+v+c)(2v+c)(2u+c)}\ , \nonumber
\end{alignat}

Finally, we recall that the repeated use of the relations (\ref{ExchAB},\ref{ExchDB},\ref{ExchBB}) allows
one to obtain the multiple actions,
\ben\label{AonSB}
&&\mA(u)\mB(\bar u)=
f(u,\bar u)\mB(\bar u)\mA(u)\\
&&\qquad\qquad+
\sum_{i=1}^m\bigg[ g(u,u_i)f(u_i,\bar u_i)\mB(\{u,\bar u_i\})\mA(u_i)
+
w(u,u_i)h(u_i,\bar u_i)\mB(\{u,\bar u_i\})\mD(u_i)\bigg]
\nonumber
\een
and
\ben\label{DonSB}
&&\mD(u)\mB(\bar u)=
h(u,\bar u)\mB(\bar u)\mD(u)\\\nonumber
&&\qquad\qquad+\sum_{i=1}^m\bigg[  k(u,u_i)h(u_i,\bar u_i)\mB(\{u,\bar u_i\})\mD(u_i)
+ n(u,u_i)f(u_i,\bar u_i)\mB(\{u,\bar u_i\})\mA(u_i)\bigg].\nonumber
\een
where, according to the notation used in this paper,
\ben
\mB(\bar u)=\mB(u_1)\dots\mB(u_m)\,,\quad \# \bar u=m,
\een
is a product of $m$ operators $\mB(u)$.

\section{Partition function}\label{secPF}

\begin{figure}[htb!]
\centering
\begin{tikzpicture}
\draw (0.1,0.1) grid (6.9,8.9);
\foreach \i in {1,...,6}
  \foreach \j in {1,...,8}
    \fill (\i,\j) circle (2pt);
\fill (0,1) node[left] {$(V_{a_1},u_{1})$};
\fill (0,2) node[left] {$(V_{a_1},-u_{1})$};
\fill (0,3) node[left] {$(V_{a_2},u_{2})$};
\fill (0,4) node[left] {$(V_{a_2},-u_{2})$};
\fill (-0.5,5.5) node[left] {$\vdots$};
\fill (0,7) node[left] {$(V_{a_{m}},u_{m})$};
\fill (0,8) node[left] {$(V_{a_m},-u_{m})$};
\fill (-3.5,4.5) node[left] {$Z^{b_1\dots b_n}_{a_1\dots a_m}(\bar u|\bar v)=$ };
\draw [decorate,decoration={brace,amplitude=10pt}]
(-3,0.5) -- (-3,8.5) ;
\fill (1,0) node[below] {$(V_{b_1},v_{1})$};
\fill (3.5,-0.2) node[below] {$\cdots$$\cdots$$\cdots$};
\fill (6,0) node[below] {$(V_{b_{n}},v_{n})$};
% reflecting ends: one semicircle per pair of rows (j,j+1), dot at the apex
\foreach \j/\lab in {1/a_1, 3/a_2, 5/a_{m-1}, 7/a_m}{
  \draw (6.9,\j) arc[start angle=-90,end angle=90,radius=0.5];
  \fill (7.4,\j+0.5) circle (2pt);
  \node[right=3pt] at (7.4,\j+0.5) {$K^{-}_{\lab}$};
}
\end{tikzpicture}
\caption{\label{matrixpartf} Inhomogeneous six vertex model on the $n \times 2m$ rectangular lattice
with general integrable reflecting end $K^-_a(u)$.}
\end{figure}
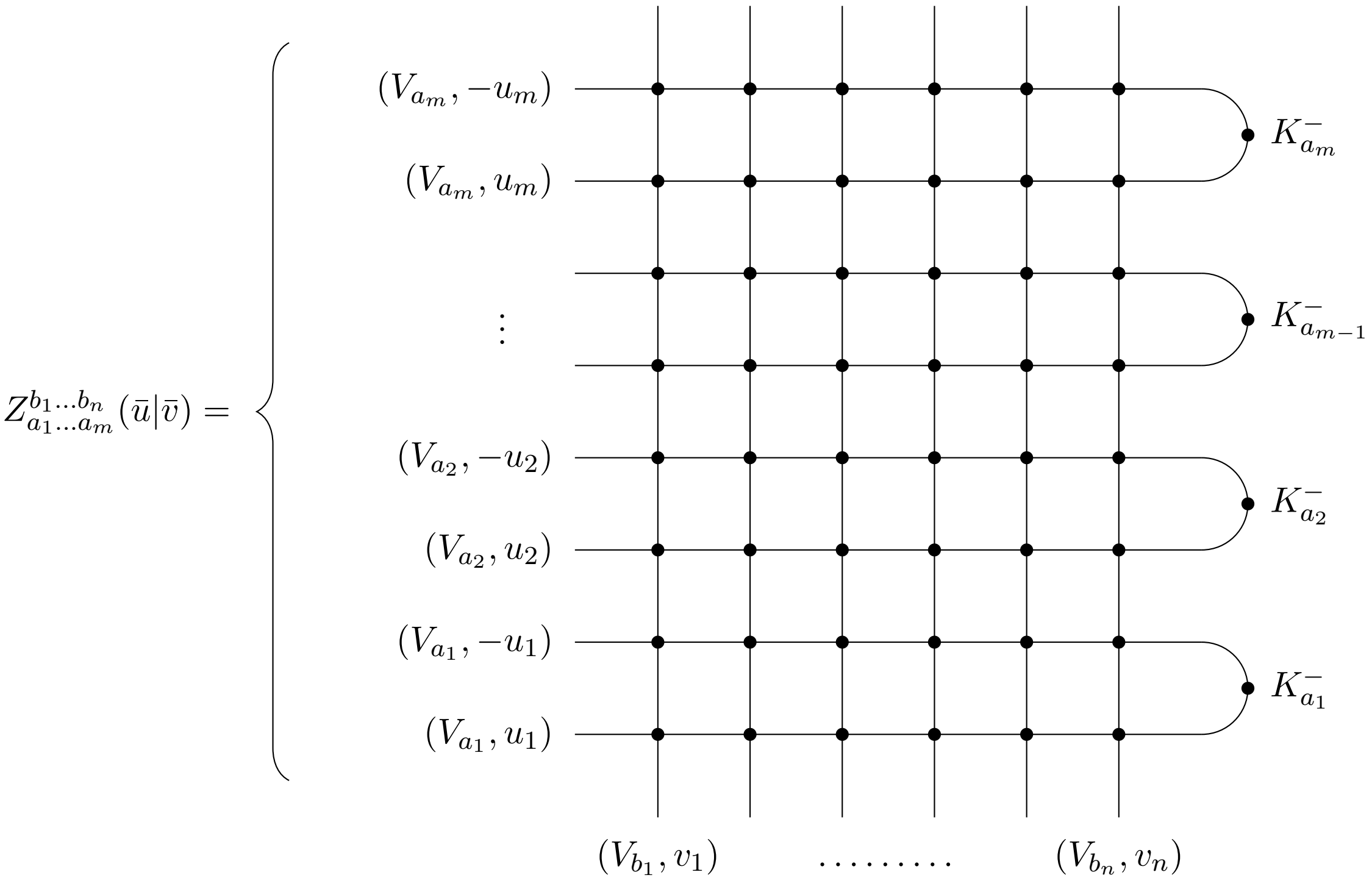

Using the building blocks  $R_{ab}(u)$ and $K_a^-(u)$ from the previous section we can define the matrix partition function
as an ordered product by,
\be\label{initZ}
Z^{b_1\dots b_n}_{a_1\dots a_m}(\bar u|\bar v)=\overrightarrow{\prod_{i=1}^m} K_{a_i}(u_i|\bar v)
\ee
which is represented in Fig. \ref{matrixpartf}. Each vertex of the lattice is given by an R-matrix whereas the boundary vertex by a $K^-$ matrix. The matrix (\ref{initZ}) acts on $V_{a_1}\otimes \cdots \otimes V_{a_m} \otimes V_{b_1} \otimes \cdots \otimes V_{b_n} $.

To obtain a scalar partition function,
we must choose the boundaries. The vertical lines can be closed with a twist $X\in GL(2)$
\be\label{Zint1}
Z_{a_1\dots a_m}(\bar u|\bar v)=
\tr_{\bar b}\Big((\prod_{i=1}^n X_{b_i}) Z^{b_1\dots b_n}_{a_1\dots a_m}(\bar u|\bar v)\Big)
\ee
resulting in an operator acting only on $V_{a_1}\otimes \cdots \otimes V_{a_m}$. The
nature of the twist $X$ determines
the type of closing (periodic, anti-periodic, etc.) \cite{BPS2024}. In this work a rank one twist $X_{b_i}=|n\> \<s|$, associated with a fixed wall-type, is considered. The vectors
\be
\ket{n}=\left(\begin{array}{c}n_1\\n_2\end{array}\right),\qquad \bra{s} = \left(\begin{array}{cc}s_1 & s_2\end{array}\right)
\ee 
are arbitrary. It follows then that the matrix (\ref{Zint1}) is given by,
\ben\label{Zint2}
Z_{a_1\dots a_m}(\bar u|\bar v)=\<S|Z^{b_1\dots b_n}_{a_1\dots a_m}(\bar u|\bar v)|N\>=
\<S|\overrightarrow{\prod_{i=1}^m} K_{a_i}(u_i|\bar v)|N\>\,,
\een
where
\ben
\<S|= \<s|\otimes\dots \otimes \<s|, \quad
|N\>=|n\>\otimes\dots \otimes |n\>\,,
\een
\begin{remark}
The use of the same twist across every vertical line guarantees the symmetry with respect to the variables $\bar v$ since $\left[R_{ab}(u),X_aX_b\right]=0$.
\end{remark}

The horizontal lines can be closed with a matrix $K^+(u)$ \cite{Skly88}. For each double-row, one can define the double-row transfer matrix
\be
t(u|\bar v)=\tr_a \left(K_a^+(u)K_a(u|\bar v)\right)
\ee
where $K^+_a(u)$ is given by (\ref{kplus}). This guarantees that $\left[t(u_1|\bar v),t(u_2|\bar v)\right]=0$. The scalar partition function
is then defined as,
\be
Z_{mn}(\bar u|\bar v)=\tr_{\bar a} \left(K_{a_1}^+(u_1)\cdots K_{a_m}^+(u_m) Z_{a_1\dots a_m}(\bar u|\bar v) \right)\,,
\ee
which, by means of (\ref{initZ}) and (\ref{Zint2}), is given by
\be\label{Zmnop}
Z_{mn}(\bar u|\bar v)=\bra{S}\left(\tr_{\bar a} \overrightarrow{\prod_{i=1}^m} K_{a_i}^+(u_i)  K_{a_i}(u_i|\bar v) \right)\ket{N}=
\bra{S} \prod_{i=1}^mt(u_i|\bar v) \ket{N}
\ee
since $K_{a_i}^+(u_i)$ only acts on the space $V_{a_i}$ and therefore commutes with $K_{a_j}(u_j|\bar v) $ for $i\neq j$. Also,
the trace $\tr_{a_i}$ only affects operators acting on $V_{a_i}$. The simplest case $m=n=1$ is illustrated in panels $(a)$ and $(b)$
Fig. \ref{smallsizeZ}.

\newcommand{\frameKm}{%
  \draw[thick] (0,1) -- (2.2,1);
  \draw[thick] (0,2) -- (2.2,2);
  \draw[thick] (1.2,0.4) -- (1.2,2.6);
  \node[dot] at (1.2,1) {};
  \node[dot] at (1.2,2) {};
  \draw[thick] (2.2,1) arc[start angle=-90,end angle=90,radius=0.5];
  \node[dot] (Km) at (2.7,1.5) {};
  \node[right=3pt] at (Km) {$K^-$};
  \node[above=2pt] at (0.5,1) {$u$};
  \node[above=2pt] at (0.5,2) {$-u$};
}

\tikzset{
  dot/.style={circle,fill,inner sep=0pt,minimum size=4.5pt},
  wall/.style={rectangle,fill,inner sep=0pt,minimum size=4.5pt},
  panel/.style={line width=0.8pt,line cap=round,line join=round},
}
\newcommand{\panelbox}{\useasboundingbox (-1.5,-0.1) rectangle (3.6,3.1);}
\newcommand{\column}{\draw (1.2,0.4) -- (1.2,2.6);}
\newcommand{\vertices}{%
  \node[dot] at (1.2,1) {};
  \node[dot] at (1.2,2) {};
  \node[anchor=north west,font=\scriptsize,inner sep=1pt] at (1.3,0.95) {$R(u-v_1)$};
  \node[anchor=south west,font=\scriptsize,inner sep=1pt] at (1.3,2.05) {$R(u+v_1)$};
  \node[below=2pt] at (0.5,1) {$u$};
  \node[above=2pt] at (0.5,2) {$-u$};
}
\newcommand{\kminus}{%
  \node[dot] (Km) at (2.7,1.5) {};
  \node[right=3pt] at (Km) {$K^-$};
}

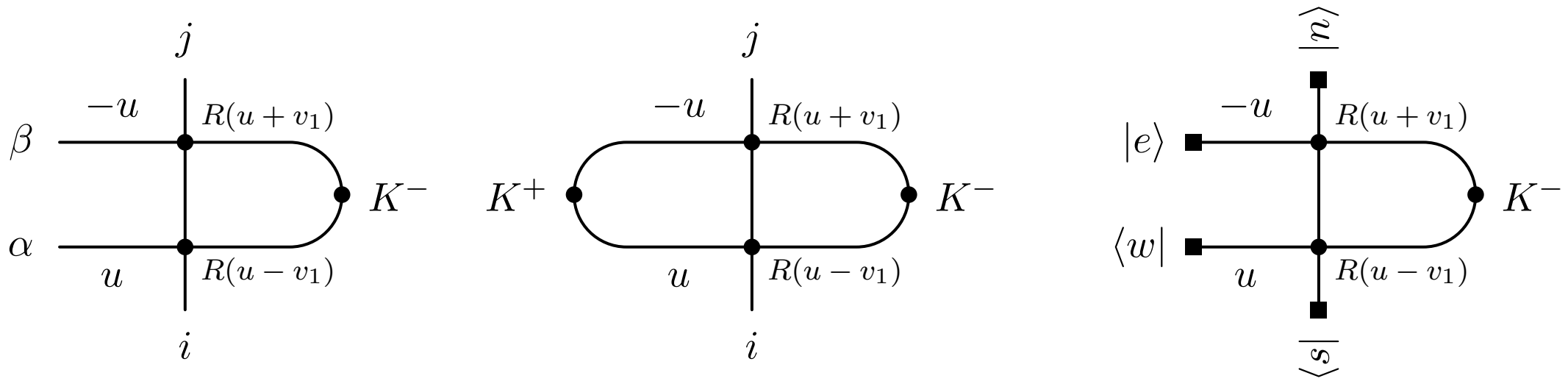
\begin{figure}[h!]
\centering
\begin{subfigure}[b]{0.32\textwidth}\centering
\resizebox{\linewidth}{!}{%
\begin{tikzpicture}[panel]
\panelbox
\draw (0,1) -- (2.2,1) arc[start angle=-90,end angle=90,radius=0.5] -- (0,2);
\column
\vertices \kminus
\node[left=3pt] at (0,1) {$\alpha$};
\node[left=3pt] at (0,2) {$\beta$};
\node[below=2pt] at (1.2,0.4) {$i$};
\node[above=2pt] at (1.2,2.6) {$j$};
%\node[anchor=west,font=\scriptsize] at (1.35,0.4) {$(V_b,\theta)$};
\end{tikzpicture}}
\caption{$(K_{\alpha\beta})_{ij}$}
\end{subfigure}\hfill
\begin{subfigure}[b]{0.32\textwidth}\centering
\resizebox{\linewidth}{!}{%
\begin{tikzpicture}[panel]
\panelbox
\draw (0,1) -- (2.2,1) arc[start angle=-90,end angle=90,radius=0.5] -- (0,2)
      arc[start angle=90,end angle=270,radius=0.5] -- cycle;
\column
\vertices \kminus
\node[dot] (Kp) at (-0.5,1.5) {};
\node[left=3pt] at (Kp) {$K^+$};
\node[below=2pt] at (1.2,0.4) {$i$};
\node[above=2pt] at (1.2,2.6) {$j$};
\end{tikzpicture}}
\caption{$(t(u))_{ij}=\mathrm{tr}_a(K^+K)_{ij}$}
\end{subfigure}\hfill
\begin{subfigure}[b]{0.32\textwidth}\centering
\resizebox{\linewidth}{!}{%
\begin{tikzpicture}[panel]
\panelbox
\draw (0,1) -- (2.2,1) arc[start angle=-90,end angle=90,radius=0.5] -- (0,2);
\column
\vertices \kminus
\node[wall] (w) at (0,1) {};
\node[wall] (e) at (0,2) {};
\node[left=3pt] at (w) {$\bra{w}$};
\node[left=3pt] at (e) {$\ket{e}$};
\node[wall] (s) at (1.2,0.4) {};
\node[wall] (n) at (1.2,2.6) {};
\node[below=3pt] at (s) {\rotatebox{90}{$\bra{s}$}};
\node[above=3pt] at (n) {$\rotatebox{90}{$\ket{n}$}$};
\end{tikzpicture}}
\caption{$(u+c)\,\bra{s}\bra{w}K\ket{e}\ket{n}$}
\end{subfigure}
\caption{\label{smallsizeZ} Simplest case $m=n=1$. (a) The matrix partition function (\ref{initZ}),
$Z^{b_1}_{a_1}(u_1|v_1)=R_{a_1b_1}(u_1-v_1)K^-_{a_1}(u_1)R_{a_1b_1}(u_1+v_1)$; $\alpha,\beta$ are the indices of $V_{a_1}$
and $i,j$ indices of $V_{b_1}$, so $(K_{\alpha\beta})_{ij}=\<\alpha|\<i|Z^{b_1}_{a_1}|\beta\>|j\>$.
(b) The transfer matrix $t=\tr_{a_1}(K^+_{a_1}Z^{b_1}_{a_1})$. (c) With $\<s|,|n\>$ closing the vertical line,
$Z_{a_1}=\<s|Z^{b_1}_{a_1}|n\>$ (\ref{Zint2}); for $K^+=(u_1+c)\ket{e}\bra{w}$,
$Z_{11}=\tr_{a_1}(K^+_{a_1}Z_{a_1})=(u_1+c)\<s|\<w|K|e\>|n\>$.}
\end{figure}

The formula (\ref{Zmnop}) gives the operator formulation of the partition function. In the following,
we restrict to the case where $K_a^+(u)$ is a rank-1 matrix such that the transfer matrix reduces
to a modified creation operator (or null transfer matrix) which can be analyzed using the modified algebraic Bethe ansatz.

\section{Modified operators}\label{secMO}

Now we consider the $K^+(u)$ matrix when its parameters are given by $q=0$ and such that $(M^+)^2=0$. In this case $K^+(u)$ is a rank-1 matrix which can be written as,
\be
K^+(u)=(u+c)|e\rangle \langle w | \quad \text{with}\quad \langle w|e\rangle=0
\ee
The transfer matrix in this case is,
\be
t(u|\bar v)=\tr_a\left( K_a^+(u)K_a(u|\bar v) \right)=(u+c) \langle w|K_a(u|\bar v) |e\rangle\equiv (u+c) \bar{\mB}(u|\bar v)
\ee
and (\ref{Zmnop}) is then given by
\be\label{Zscalar}
Z_{mn}(\bar u|\bar v)=\prod_{i=1}^m(u_i+c)\<S|\bar{\mB}(\bar u|\bar v)|N\>\,.
\ee
\begin{remark}
A brief recall on notation: $\bar{\mB}(\bar u|\bar v)=\prod_{i=1}^m \bar{\mB}(u_i|\bar v)$ with $\# \bar v=n$.
\end{remark}
Additional modified operators that form a reflection algebra together with $\bar\mB(u)$ can be introduced. For that, we need to complete $\ket{e}$ and $\bra{w}$ to basis. Let us introduce $\ket{f}$ and $\bra{y}$ such that,
\be
\langle y|e \rangle = 1, \quad \langle w| f\rangle =1, \quad \langle y|f \rangle=0 
\ee
Then, define
\be
Q=\left(\ket{f}, \ket{e}\right)\quad \text{and} \quad Q^{-1}=\left(\begin{array}{c}
       \bra{w} \\ \bra{y}
      \end{array}
\right)
\ee
The transformation $Q_a^{-1}K_a(u)Q_a$ is an isomorphism of the reflection algebra, so the operators 
\ben
&&\bar{\mA}(u) = \bra{w} K_a(u) \ket{f},\\
&& \bar{\mC}(u) =\bra{y} K_a(u) \ket{f} ,\\
&& \bar{\mD}(u)=\bra{y} K_a(u) \ket{e}-\frac{c}{2u+c}\bra{w} K_a(u) \ket{f}
\een
satisfy, for example, the same relations (\ref{ExchAB},\ref{ExchDB},\ref{ExchBB}) as well as
the off-shell actions (\ref{AonSB},\ref{DonSB}).

\begin{remark}
Note that the transfer matrix can also be seen as,
\ben
t(u)&=&\tr_a \left(K^+_a(u)Q_a \bar K_a(u) Q_a^{-1}\right)=
\tr_a\left(Q_a^{-1}K^+_a(u)Q_a \bar K_a(u) \right)
\nonumber\\&=&\tr_a\left(\left(
\begin{array}{cc}
 0 & 0 \\
 (c+u) & 0 \\
\end{array}
\right)\left(\begin{array}{c c}
       \bar\mA(u) & \bar\mB(u)\\
       \bar\mC(u) & \bar\mD(u)+\frac{c}{2u+c}\bar\mA(u)
      \end{array}
\right)_a\right)\,,
\een
where $\bar K_a(u)=Q_a^{-1}K_a(u)Q_a$.
\end{remark}

\subsection{Modified representation theory}

In order to apply the linear system method, we must know how
the modified operators act on states belonging to $\mathbb{C}^{\otimes n}$, that is, states on the top or at the bottom of the lattice. It turns out that such actions can be obtained for states built from eigenvectors of the $K^-(u)$ matrix.

To show that, introduce
\be
G=\left(\ket{g(r)}, \ket{g(-r)}\right)
\ee
with
\be
\ket{g(r)}=\left(\begin{array}{c}m_{11}+r \\ m_{21}\end{array}\right),\quad r^2=m_{11}^2+m_{12}m_{21}
\ee
where $\ket{g(r)}$ are the eigenvectors of the matrix $K^-(u)$ with eigenvalues
$p + u r$. Introduce also the associated left eigenvectors of $K^-(u)$ given by,
\be
\bra{g(r)}=\left(\begin{array}{cc} \frac{1}{2r},\,\, & \frac{r-m_{11}}{2rm_{21}}\end{array}\right).
\ee

From now, we impose that the state on the top of the lattice is given by,
\be\label{northchoice}
\ket{N} = \ket{g(r)}^{\otimes n}
\ee
and that the state on the bottom of the lattice is either
\be\label{southchoicem}
\bra{S}=\bra{g(-r)}^{\otimes n}\equiv \bra{S^-}\,,
\ee
or
\be\label{southchoicep}
\bra{S}=\bra{g(r)}^{\otimes n}\equiv \bra{S^+}\,.
\ee

Using the matrix $G$ one can introduce a second set of modified operators defined by,
\be
\left(\begin{array}{c c}
       \mA_g(u) & \mB_g(u)\\
      \mC_g(u) & \mD_g(u)+\frac{c}{2u+c}\mA_g(u)
      \end{array}
\right)_a=G_a^{-1}K_a(u)G_a\,.
\ee
Since $[R_{ab}(u),G_aG_b]=0$, one has
\be
G_a^{-1}R_{ab}(u)G_a=G_bR_{ab}(u)G_b^{-1},
\ee
and, inserting identities
$G_aG_a^{-1}$ between the factors of the double-row monodromy matrix (\ref{eqB}), one gets
\be
G_a^{-1}K_a(u)G_a=G_{\bar b}\,T_a(u)\,\big(G_a^{-1}K^-_a(u)G_a\big)\,\hat T_a(u)\,G_{\bar b}^{-1},
\qquad G_{\bar b}=\prod_{j=1}^nG_{b_j},
\ee
where $G_a^{-1}K_a^-(u)G_a=\diag(p+ur,\,p-ur)_a$. Moreover, since
\be
G\ket{1}=\ket{g(r)},\quad G\ket{2}=\ket{g(-r)},\quad
\bra{1}G^{-1}=\bra{g(r)},\quad \bra{2}G^{-1}=\bra{g(-r)},
\ee
where $\{\ket{1},\ket{2}\}$ and $\{\bra{1},\bra{2}\}$ form the computational basis,
the wall states read
\be
\ket{N}=G_{\bar b}\ket{1}^{\otimes n},\qquad \bra{S^+}=\bra{1}^{\otimes n}G_{\bar b}^{-1},\qquad
\bra{S^-}=\bra{2}^{\otimes n}G_{\bar b}^{-1}.
\ee
Therefore, the actions of $\{\mA_g(u),\mB_g(u),\mC_g(u),\mD_g(u)\}$ on these states reduce to the
actions of the usual double-row operators with a (modified) diagonal $K^-$-matrix on the states
$\ket{1}^{\otimes n}$, $\bra{1}^{\otimes n}$ and $\bra{2}^{\otimes n}$, which are reference states of
the monodromy matrices $T_a(u)$ and $\hat T_a(u)$ \cite{Skly88}.

The following right actions on $\ket{N}$ are obtained,
\be
 \mA_g(u)\ket{N}=\Lambda_{\mA}^{+}(u)\ket{N},\quad
\mD_g(u)\ket{N}=\Lambda_{\mD}^{+}(u)\ket{N},\quad
 \mC_g(u)\ket{N}=0
\ee
whereas the left actions on $\bra{S^+}$ are given by,
\be
 \bra{S^+}\mA_g(u)=\Lambda_{\mA}^{+}(u)\bra{S^+},\quad
\bra{S^+}\mD_g(u)=\Lambda_{\mD}^{+}(u)\bra{S^+},\quad
 \bra{S^+}\mB_g(u)=0\,,
\ee
with eigenvalues,
\ben\label{LAMADp}
\Lambda_{\mA}^+(u)&=&\frac{1}{c^{2n}}(p+ur)\prod_{i=1}^n\left((u+c)^2-v_i^2\right),\nonumber\\
\qquad
\Lambda_{\mD}^+(u)&=&\frac{2u}{c^{2n}(2u+c)}(p-(u+c)r)\prod_{i=1}^n\left(u^2-v_i^2\right)\,.
\een
Observe that $\Lambda_{\mD}^+(u)=\phi(-u-c)\Lambda_{\mA}^+(-u-c)$ with
\be\label{defphi^}
\phi(u)=\frac{2 (u+c)}{2 u+c}\,.
\ee

Similarly, the actions on $\bra{S^-}$ are given by,
\ben
\bra{S^-}\mA_g(u)&=&\left[\Lambda_\mA^{-}(u)+\frac{c}{2u+c}\Lambda_\mD^{-}(u)\right]\bra{S^-},\nonumber\\
\bra{S^-}\mD_g(u)&=&\left[-\frac{c}{2u+c}\Lambda_\mA^{-}(u)+\frac{4u(u+c)}{(2u+c)^2}\Lambda_\mD^{-}(u)\right]\bra{S^-},\nonumber\\
\bra{S^-}\mC_g(u)&=&0,
\een
where
\ben\label{LAMADm}
\Lambda_{\mD}^-(u)&=&\frac{1}{c^{2n}}(p-ur)\prod_{i=1}^n\left((u+c)^2-v_i^2\right),\nonumber\\
\Lambda_{\mA}^-(u)&=&\frac{2u}{c^{2n}(2u+c)}(p+(u+c)r)\prod_{i=1}^n\left(u^2-v_i^2\right)\,.
\een
Note that $\Lambda_{\mD}^\mp(u)=\Lambda_{\mA}^\pm(u)|_{r\rightarrow-r}$ as well as
the relation $\Lambda_{\mA}^-(u)=\phi(-u-c)\Lambda_{\mD}^-(-u-c)$.

Now, by means of the relation
\be
Q_a\left(\begin{array}{c c}
       \bar\mA(u) & \bar\mB(u)\\
       \bar\mC(u) & \bar\mD(u)+\frac{c}{2u+c}\bar\mA(u)
      \end{array}
\right)_aQ_a^{-1}=G_a\left(\begin{array}{c c}
       \mA_g(u) & \mB_g(u)\\
      \mC_g(u) & \mD_g(u)+\frac{c}{2u+c}\mA_g(u)
      \end{array}
\right)_aG_a^{-1}
\ee
the actions of the bar-operators on $\ket{N}$ as well as $\bra{S^\pm}$ can be easily computed. One finds,
\ben
\label{repA}&&\bar{\mA}(u)\ket{N}=\Lambda_\mA^+(u)\ket{N} -\frac{\langle y|g(r)\rangle}{\langle w|g(r)\rangle}\bar{\mB}(u)\ket{N},\\
\label{repD}&&\bar{\mD}(u)\ket{N}=\Lambda_\mD^+(u)\ket{N} +\phi(u)\frac{\langle y|g(r)\rangle}{\langle w|g(r)\rangle}\, \bar{\mB}(u)\ket{N}
\een
and
\ben
\label{drepA}\bra{S^+}\bar{\mA}(u)&=&\left(\frac{c}{2u+c}\Lambda_\mA^+(u)+\Lambda_\mD^+(u)\right)\bra{S^+} +\frac{\langle g(r)|f\rangle}{\langle g(r)|e\rangle}\bra{S^+}\bar{\mB}(u),\\
\label{drepD}\bra{S^+}\bar{\mD}(u)&=&
\left(\frac{4u(u+c)}{(2u+c)^2}\Lambda_\mA^+(u)-\frac{c}{2u+c}\Lambda_\mD^+(u)\right)
\bra{S^+} \nonumber\\&-&\phi(u)\frac{\langle g(r)|f\rangle}{\langle g(r)|e\rangle}\,\bra{S^+} \bar{\mB}(u)\,,
\een
as well as,
\ben
\label{drepAh}\bra{S^-}\bar{\mA}(u)&=&\left(\Lambda_\mA^-(u)+\frac{c}{2u+c}\Lambda_\mD^-(u)\right)\bra{S^-} -\frac{\langle y|g(r)\rangle}{\langle w|g(r)\rangle}\bra{S^-}\bar{\mB}(u),\\
\label{drepDh}\bra{S^-}\bar{\mD}(u)&=&
\left(-\frac{c}{2u+c}\Lambda_\mA^-(u)+\frac{4u(u+c)}{(2u+c)^2}\Lambda_\mD^-(u)\right)
\bra{S^-}\nonumber\\&+&\phi(u)\frac{\langle y|g(r)\rangle}{\langle w|g(r)\rangle}\,\bra{S^-} \bar{\mB}(u)\,.
\een

\subsection{Modified multiple actions}

The results of the previous section are now used to compute the multiple actions (\ref{AonSB},\ref{DonSB}) acting on the state $\ket{N}$. Recall that the relations  (\ref{AonSB},\ref{DonSB}) are also satisfied by the operators $\{\bar\mA(u),\bar\mB(u),\bar\mD(u)\}$. For convenience, introduce the state
\be
\ket{\Psi(\bar u)} = \bar\mB(\bar u)\ket{N}, \quad \# \bar{u}=m\,,
\ee
which also depends on the variables $\bar v$, with $\# \bar{v}=n$. 
Using the representation theory (\ref{repA},\ref{repD}) and the identity,
\ben
f(u,\bar u)+\sum_{i=1}^m\left(g(u,u_i)f(u_i,\bar u_i)-w(u,u_i)h(u_i,\bar u_i)\phi(u_i)\right)=1,
\een
\ben
\phi(u)h(u,\bar u)+\sum_{i=1}^m\left(k(u,u_i)h(u_i,\bar u_i)\phi(u_i)-n(u,u_i)f(u_i,\bar u_i)\right)=\phi(u),
\een
we can evaluate,
\ben\label{AbaronPSI}
\bar\mA(u)|\Psi(\bar u)\rangle&=&
f(u,\bar u)\Lambda_\mA^+(u)|\Psi(\bar u)\rangle-\frac{\langle y|g(r)\rangle}{\langle w|g(r)\rangle}\bar\mB(u)|\Psi(\bar u)\rangle\nonumber\\&+&
\sum_{i=1}^m\left(g(u,u_i)f(u_i,\bar u_i)\Lambda_\mA^+(u_i)+w(u,u_i)h(u_i,\bar u_i)\Lambda_\mD^+(u_i)\right)|\Psi(\{u,\bar u_i\})\rangle,\nonumber\\
\een
as well as,
\ben\label{DbaronPSI}
\bar\mD(u)|\Psi(\bar u)\rangle&=&
h(u,\bar u)\Lambda_\mD^+(u)|\Psi(\bar u)\rangle+\phi(u)\frac{\langle y|g(r)\rangle}{\langle w|g(r)\rangle}\bar\mB(u)|\Psi(\bar u)\rangle\nonumber\\&+&
\sum_{i=1}^m\left(n(u,u_i)f(u_i,\bar u_i)\Lambda_\mA^+(u_i)+k(u,u_i)h(u_i,\bar u_i)\Lambda_\mD^+(u_i)\right)|\Psi(\{u,\bar u_i\})\rangle,\nonumber\\
\een
which are the core of the linear system approach, considered in the following. Recall that
the rational functions appearing in the off-shell actions are listed in eq. (\ref{eq:fg}).

\section{Linear system for the partition function}\label{secLS}

From the actions (\ref{AbaronPSI},\ref{DbaronPSI}), we can derive linear relations satisfied by the partition function (\ref{Zscalar}) as follows. First, introduce an additional variable $u_{m+1}$ and the enlarged set $\tilde u=\{u_1,\dots,u_{m+1}\}$. Then, project $\bra{S^\pm}$ on equation (\ref{AbaronPSI}) to obtain, 
\ben\label{SpmAright}
&&\bra{S^\pm}\bar\mA(u_k)|\Psi(\tilde u_k)\rangle=
f(u_k,\tilde u_k)\Lambda_\mA^+(u_k)\langle S^\pm|\Psi(\tilde u_k)\rangle-
\frac{\langle y|g(r)\rangle}{\langle w|g(r)\rangle}\langle S^\pm|\Psi(\tilde u)\rangle\nonumber\\&&+
\sum_{i=1,i\neq k}^{m+1}\left(g(u_k,u_i)f(u_i,\tilde u_{k,i})\Lambda_\mA^+(u_i)+w(u_k,u_i)h(u_i,\tilde u_{k,i})\Lambda_\mD^+(u_i)\right)\langle S^\pm|\Psi(\tilde u_{i})\rangle,
\een
and on equation (\ref{DbaronPSI}) to get,
\ben\label{SpmDright}
&&\bra{S^\pm}\bar\mD(u_k)|\Psi(\tilde u_k)\rangle=
h(u_k,\tilde u_k)\Lambda_\mD^+(u_k)\langle S^\pm|\Psi(\tilde u_k)\rangle+\phi(u_k)
\frac{\langle y|g(r)\rangle}{\langle w|g(r)\rangle}\langle S^\pm|\Psi(\tilde u)\rangle\nonumber\\&&+
\sum_{i=1,i\neq k}^{m+1}\left(n(u_k,u_i)f(u_i,\tilde u_{k,i})\Lambda_\mA^+(u_i)+k(u_k,u_i)h(u_i,\tilde u_{k,i})\Lambda_\mD^+(u_i)\right)\langle S^\pm|\Psi(\tilde u_{i})\rangle\,.
\een
Note then that these quantities can also be computed by using the left actions
(\ref{drepAh},\ref{drepDh}), leading to,
\ben\label{SmAleft}
&&\bra{S^-}\bar\mA(u_k)|\Psi(\tilde u_k)\rangle=
\left(\Lambda_\mA^-(u_k)+\frac{c}{2u_k+c}\Lambda_\mD^-(u_k)\right)\bra{S^-}\Psi(\tilde u_k)\rangle-\frac{\langle y|g(r)\rangle}{\langle w|g(r)\rangle}\bra{S^-} \Psi(\tilde u)\rangle,\nonumber\\
\een
\ben\label{SmDleft}
&&\bra{S^-}\bar\mD(u_k)|\Psi(\tilde u_k)\rangle=
\left(-\frac{c}{2u_k+c}\Lambda_\mA^-(u_k)+\frac{4u_k(u_k+c)}{(2u_k+c)^2}\Lambda_\mD^-(u_k)\right)\bra{S^-}\Psi(\tilde u_k)\rangle
\nonumber\\&&\qquad\qquad\qquad\qquad+\phi(u_k)\frac{\langle y|g(r)\rangle}{\langle w|g(r)\rangle}\bra{S^-} \Psi(\tilde u)\rangle,
\een
for the bottom state $\bra{S^-}$. Similarly, using the left actions
(\ref{drepA},\ref{drepD}), one gets
\ben\label{SpAleft}
&&\bra{S^+}\bar\mA(u_k)|\Psi(\tilde u_k)\rangle=
\left(\frac{c}{2u_k+c}\Lambda_\mA^+(u_k)+\Lambda_\mD^+(u_k)\right)\bra{S^+}\Psi(\tilde u_k)\rangle +\frac{\langle g(r)|f\rangle}{\langle g(r)|e\rangle}\bra{S^+} \Psi(\tilde u)\rangle\nonumber\\
\een
\ben\label{SpDleft}
&&\bra{S^+}\bar\mD(u_k)|\Psi(\tilde u_k)\rangle=
\left(\frac{4u_k(u_k+c)}{(2u_k+c)^2}\Lambda_\mA^+(u_k)-\frac{c}{2u_k+c}\Lambda_\mD^+(u_k)\right)\bra{S^+}\Psi(\tilde u_k)\rangle \nonumber\\&&
\qquad\qquad\qquad\qquad-\phi(u_k)\frac{\langle g(r)|f\rangle}{\langle g(r)|e\rangle}\bra{S^+} \Psi(\tilde u)\rangle\nonumber\\
\een
for the bottom state $\bra{S^+}$.

Now, on the one hand, identifying
\be\label{Zm}
Z_{m+1}^-(\tilde u)=\bra{S^-} \Psi(\tilde u)\rangle
\ee
we can see that (\ref{SpmAright},\ref{SpmDright})
together with (\ref{SmAleft},\ref{SmDleft}) determines a homogeneous linear system for $Z_{m}^-$. On the other hand, by setting 
\be\label{Zp}
Z_{m+1}^+(\tilde u)=\bra{S^+} \Psi(\tilde u)\rangle
\ee
we can observe that (\ref{SpmAright},\ref{SpmDright})
together with (\ref{SpAleft},\ref{SpDleft}) fix equations connecting $Z_{m+1}^+$ to a linear combination of $Z_{m}^+$. The $Z_{m+1}^+$ can however be eliminated by a simple linear combination. All together, we can obtain a homogeneous system for $Z_{m}^+$ and one for
$Z_{m}^-$. Both have the same structure,
\be\label{LS}
\sum_{i=1}^{m+1}{M}_{k,i}^\pm X_i^\pm = 0,\quad X_i^\pm = Z_{m}^\pm(\tilde u_i),\quad k=1,\dots,m+1
\ee
where
\ben\label{M}
M_{k,i}^\pm&=&-\delta_{k,i}\Lambda_{\mA\mD}^\pm(u_i)
\nonumber\\
&+&
\left(\phi(u_k)\frac{g(u_k,u_i)}{f(u_i,u_k)}+\frac{n(u_k,u_i)}{f(u_i,u_k)}\right)f(u_i,\tilde u_i)\Lambda_\mA^+(u_i)
\nonumber\\
&+&
\left(\phi(u_k)\frac{w(u_k,u_i)}{h(u_i,u_k)}+\frac{k(u_k,u_i)}{h(u_i,u_k)}\right)h(u_i,\tilde u_i)\Lambda_\mD^+(u_i)\,,
\een
and
\ben\label{LAMAD}
\Lambda_{\mA\mD}^-(u)=\Lambda_\mA^-(u)+\phi(u)\Lambda_\mD^-(u)\,,\qquad
\Lambda_{\mA\mD}^+(u)=\phi(u)\Lambda_\mA^+(u)+\Lambda_\mD^+(u)
\een
are the contributions for the diagonals that distinguish each case. Introducing the double-row
Baxter Q function,
\be\label{Qdouble}
Q(u,v)=U(u)-U(v)=(u-v)(u+v+c)
\ee
and simplifying the terms between parenthesis in expression (\ref{M}) we can write,
\ben\label{M1}
M_{k,i}^\pm&=&-\delta_{k,i}\Lambda_{\mA\mD}^\pm(u_i)
\nonumber\\
&+&
\frac{2c(u_k+c)\phi(-u_i-c)}{Q(u_k,u_i-c)}\frac{Q(u_i-c,\tilde u_i)}{Q(u_i,\tilde u_i)}\Lambda_\mA^+(u_i)
-
\frac{2c(u_k+c)}{Q(u_k,u_i+c)}\frac{Q(u_i+c,\tilde u_i)}{Q(u_i,\tilde u_i)}\Lambda_\mD^+(u_i)\,,
\nonumber\\
\een
which will be useful in the following.

Up to the trivial overall factor $\prod_{i=1}^m(u_i+c)$, the functions (\ref{Zm}) and (\ref{Zp})
are precisely the scalar partition function (\ref{Zscalar}). 

\subsection{Solution of the linear systems}
Clearly, the linear systems (\ref{LS}) have non-trivial solutions if and only if $\det_{m+1}(M^\pm)=0$,
which implies that $\rank(M^\pm)\leq m$. In the following, we show that
\begin{itemize}
\item $\det_{m+1}(M^+)=0$ and $\rank(M^+)=m$, for any $m$ and $n$;
\item $\det_{m+1}(M^-)=0$ and $\rank(M^-)=m$, for $n\leq m$;
\item $\det_{m+1}(M^-)\neq0$, for $n>m$ and generic $\tilde u$.
\end{itemize}
In the first two cases, the solution is unique up to normalization, while the case $M^-$ for $n>m$ only
admits the trivial solution $X^-_i=0$.

To proceed, one follows \cite{BS19,BPS21} and looks for an equivalent simpler linear system. It can indeed
be obtained by the following transformation of (\ref{LS}),
\be
\Omega^\pm = WM^\pm D
\ee
with
\be
W_{a,k}=\frac{\mathcal{W}_a(U(u_k))}{(u_k+c)Q(u_k,\tilde u_k)},\quad D_{i,j}=\delta_{i,j}Q(u_j,\tilde u_j)
\ee 
where 
\be\label{polW}
\mathcal{W}_a(U)=\sum_{b=0}^m C_{ab}U^b
\ee
is a polynomial of degree at most $m$ in the variable $U(u)$ given by (\ref{bigU}). By hypothesis, the determinant of the matrix $(C_{ab})$ is non-null, that is, the set of polynomials $\mathcal{W}_a$ form a basis of the space of polynomials of degree at most $m$ in $U$. Also, $U(u_i)\neq U(u_j)$ is assumed for any pair $(i,j)$. 
Then, it follows that
\be
\det{W}=\frac{\det_{m+1}C}{\prod_{j=1}^{m+1}(u_j+c)\,\Delta(\tilde u)}\neq 0\,,
\ee
where, for a set of variables $\bar x=\{x_1,\dots,x_k\}$,
\be\label{Deltadef}
\Delta(\bar x)=\prod_{1\leq j<l\leq k}Q(x_j,x_l)=\prod_{1\leq j<l\leq k}\left(U(x_j)-U(x_l)\right)
\ee
is introduced for convenience.
Since $W$ and $D$ are invertible, the rank of $M^\pm$ is given by the rank of $\Omega^\pm$. Using the identities,
\be
\sum_{k=1}^{m+1}\frac{\mathcal{W}_a(U(u_k))}{Q(u_k,\tilde u_k)Q(u_k,u_j\pm c)}=-\frac{\mathcal{W}_a(U(u_j\pm c))}{Q(u_j\pm c,\tilde u)}
\ee
we get the simplified expression,
\ben\label{Omega}
\Omega^\pm_{a,j}&=&\frac{2}{(2u_j+c)}\Lambda_{\mA}^+(u_j)\mathcal{W}_a(U(u_j-c))
+\frac{1}{(u_j+c)}\Lambda_{\mD}^+(u_j)\mathcal{W}_a(U(u_j+c))
\nonumber\\&-&\frac{1}{u_j+c}\Lambda_{\mA\mD}^\pm(u_j)\mathcal{W}_a(U(u_j))\,,
\een
where the $j$-th column  only depend on the variable $u_j$, whereas the row dependence is dictated by the polynomial $\mathcal{W}_a$. To show that $\det_{m+1}(\Omega^\pm)=0$, it suffices to find a vanishing row of the matrix by appropriately choosing $\mathcal{W}_a$.  
At this point, it is convenient to use
(\ref{LAMADp},\ref{LAMADm},\ref{LAMAD}) to write explicitly
\ben\label{OMp1}
&&\Omega^+_{a,j}=\frac{2}{c^{2n}(2u_j+c)}\Bigg\{
(p+ru_j)\bigg[\mathcal{W}_a(U(u_j-c))-\mathcal{W}_a(U(u_j))\bigg]
\prod_{i=1}^n\left((u_j+c)^2-v_i^2\right)\nonumber\\&&\quad\quad+
\frac{u_j}{(u_j+c)}(p-r(u_j+c))\bigg[\mathcal{W}_a(U(u_j+c))-\mathcal{W}_a(U(u_j))\bigg]
\prod_{i=1}^n\left(u_j^2-v_i^2\right)
\Bigg\}
\een
and
\ben\label{OMm1}
&&\Omega^-_{a,j}=\frac{2}{c^{2n}(2u_j+c)}
\nonumber\\
&&\times
\Bigg\{
\bigg[(p+ru_j)\mathcal{W}_a(U(u_j-c))-(p-ru_j)\mathcal{W}_a(U(u_j))\bigg]
\prod_{i=1}^n\left((u_j+c)^2-v_i^2\right)\nonumber\\&&+
\frac{u_j}{(u_j+c)}\bigg[(p-r(u_j+c))\mathcal{W}_a(U(u_j+c))-(p+r(u_j+c))\mathcal{W}_a(U(u_j))\bigg]
\prod_{i=1}^n\left(u_j^2-v_i^2\right)
\Bigg\}.\nonumber\\
\een
In this form, we can note that each term inside the brackets is the product of a factor involving
the polynomial $\mathcal{W}_a$ and a factor involving only the inhomogeneities $\bar v$. This motivates
the introduction of the polynomials
\be\label{Bpm}
B^\pm_a(u)=(p+ru)\mathcal{W}_a(U(u-c))-(p\pm ru)\mathcal{W}_a(U(u)),\qquad
P(u)=\prod_{i=1}^n\left(u^2-v_i^2\right),
\ee
such that both (\ref{OMp1}) and (\ref{OMm1}) can be written as $\Omega^\pm_{a,j}=\Omega^\pm_a(u_j)$, with
\be\label{OMunified}
\Omega^\pm_a(u)=\frac{2}{c^{2n}(u+c)(2u+c)}\bigg[(u+c)B^\pm_a(u)P(u+c)+uB^\pm_a(-u-c)P(u)\bigg]\,,
\ee
which follows simply from the symmetry relations
\be\label{Usym}
U(-u-c)=U(u),\qquad U(-u-2c)=U(u+c),\qquad P(-u)=P(u).
\ee

Let us also note that (\ref{Bpm}) can be expanded using (\ref{polW}), leading to,
\ben\label{Bexp}
B^-_a(u)&=&u\sum_{b=0}^mC_{ab}\sum_{\ell=0}^b\beta_{b\ell}\,u^{2\ell},\nonumber\\
B^+_a(u)&=&u(p+ru)\sum_{b=1}^mC_{ab}\sum_{\ell=0}^{b-1}\gamma_{b\ell}\,u^{2\ell},
\een
with
\be\label{betagamma}
\beta_{b\ell}=2c^{2(b-\ell)}\left[r\binom{b}{2b-2\ell}-\frac{p}{c}\binom{b}{2b-2\ell-1}\right],\qquad
\gamma_{b\ell}=-2c^{2b-2\ell-1}\binom{b}{2b-2\ell-1},
\ee
and the convention $\binom{b}{-1}=0$. In particular, $\beta_{bb}=2r$ and $\gamma_{b,b-1}=-2cb$. Note that
$B^-_a(u)$ and $B^+_a(u)/(p+ru)$ are odd, and that the coefficient $C_{a0}$ does not appear in $B^+_a(u)$, since $\mathcal{W}_a=1$
gives $B^+_a=0$.

Now, consider an arbitrary linear combination of rows,
\be\label{combomega}
\Omega^\pm(u)=\sum_{a=1}^{m+1}\alpha_a\Omega^\pm_a(u)\,.
\ee
By linearity, we have
\be\label{auxomega}
\Omega^\pm(u)=\frac{2}{c^{2n}(u+c)(2u+c)}\bigg[(u+c)B^\pm(u)P(u+c)+uB^\pm(-u-c)P(u)\bigg],
\ee
where $B^\pm(u)$ are given by (\ref{Bpm}) with $\mathcal{W}_a$ replaced by
\be\label{WtoWa}
\mathcal{W}=\sum_{a=1}^{m+1}\alpha_a\mathcal{W}_a=\sum_{b=0}^m d_bU^b,\qquad
d_b=\sum_{a=1}^{m+1}\alpha_aC_{ab}\,,
\ee
that is, by (\ref{Bexp}),
\ben\label{Bcomb}
B^-(u)&=&u\sum_{b=0}^md_b\sum_{\ell=0}^b\beta_{b\ell}\,u^{2\ell},\nonumber\\
B^+(u)&=&u(p+ru)\,E(u),\qquad E(u)=\sum_{b=1}^md_b\sum_{\ell=0}^{b-1}\gamma_{b\ell}\,u^{2\ell}.
\een

\begin{remark}\label{remWd}
Since $\det C\neq0$, the relation $d_b=\sum_{a=1}^{m+1}\alpha_aC_{ab}$ in (\ref{WtoWa}) is a one-to-one
correspondence between the coefficients $\{\alpha_1,\dots,\alpha_{m+1}\}$ of the linear combination
(\ref{combomega}) and the coefficients $\{d_0,\dots,d_m\}$ of the polynomial $\mathcal{W}$. In particular,
the $\alpha_a$ are not all zero if and only if $\mathcal{W}$ is a non-zero polynomial, and any condition on
$\mathcal{W}$ obtained below can be translated back into a condition on the $\alpha_a$, as done in the
proofs of Lemmas~\ref{lem1}, \ref{lem2} and~\ref{lem3}.
\end{remark}

The determinants $\det_{m+1}(\Omega^\pm)$ vanish identically in $\tilde u$ if and only if $\Omega^\pm(u)=0$ for
all $u$, provided that at least one $\alpha_a$ is not zero, that is, by Remark~\ref{remWd}, for some non-zero
polynomial $\mathcal{W}$. As shown below, this condition can be satisfied for $\Omega^+$ for any $n$ and $m$,
while for $\Omega^-$ only if $n\leq m$.

\begin{lemma}\label{lemA}
$\Omega^+(u)=0$ for all $u$ if and only if $\mathcal{W}$ is a constant, that is, if and only if $d_b=0$,
$b=1,\dots,m$.
\end{lemma}
\begin{proof}
By (\ref{Bcomb}), $B^+(u)=u(p+ru)E(u)$, where $E$ is an even polynomial of degree at most $2(m-1)$.
Therefore, using (\ref{Usym}),
\be
B^+(-u-c)=-(u+c)\big(p-r(u+c)\big)E(u+c),
\ee
the bracket in (\ref{auxomega}) becomes
\be
u(u+c)\Big[(p+ru)E(u)P(u+c)-\big(p-r(u+c)\big)E(u+c)P(u)\Big].
\ee
It is clear that if $E\equiv0$ the bracket vanishes. Conversely, at $u=\pm v_k$ the second term inside the
brackets vanishes, since $P(\pm v_k)=0$, so that
\be
(p\pm rv_k)E(\pm v_k)P(\pm v_k+c)=0\Rightarrow E(\pm v_k)=0
\ee
for generic $\bar v$. Since $E$ vanishes at the $2n$ distinct zeros of $P$, we have $E(u)=P(u)R(u)$, with $R$
an even polynomial, and the bracket in (\ref{auxomega}) becomes
\be
u(u+c)P(u)P(u+c)\Big[(p+ru)R(u)-\big(p-r(u+c)\big)R(u+c)\Big]\,,
\ee
which vanishes if and only if $(p+ru)R(u)=(p-r(u+c))R(u+c)$. This condition cannot be fulfilled by a
non-zero $R$, since $r\neq0$ leads to opposite coefficients for the highest powers of $u$ on the two sides.
Therefore, $R\equiv0$ and $E\equiv0$. Finally, by (\ref{Bcomb}), $E\equiv0$ gives the homogeneous system
$\sum_{b=\ell+1}^m d_b\gamma_{b\ell}=0$, $\ell=0,\dots,m-1$, for $\{d_1,\dots,d_m\}$. Since $\gamma_{b\ell}=0$
for $\ell\geq b$ and $\gamma_{b,b-1}=-2cb\neq0$, we have $\det(\gamma_{b\ell})\neq0$, so that $d_b=0$ for
$b=1,\dots,m$, that is, $\mathcal{W}$ is a constant.
\end{proof}

\begin{lemma}\label{lemB}
$\Omega^-(u)=0$ for all $u$ if and only if $B^-(u)=\lambda\,uP(u)$, with $\lambda$ a constant, that is,
if and only if
\be\label{betasystem}
\sum_{b=\ell}^m d_b\beta_{b\ell}=\lambda(-1)^{n-\ell}\mathfrak{e}_{n-\ell}(v_1^2,\dots,v_n^2),
\quad \ell=0,\dots,\max(m,n),
\ee
where $\beta_{b\ell}$ is given by (\ref{betagamma}), the left-hand side vanishes for $\ell>m$,
$\mathfrak{e}_j$ is the $j$-th elementary symmetric polynomial, and $\mathfrak{e}_j=0$ for $j<0$.
\end{lemma}
\begin{proof}
Recall that $B^-(u)$ is odd in $u$, so that the bracket in (\ref{auxomega}) becomes
\be
(u+c)B^-(u)P(u+c)-uB^-(u+c)P(u).
\ee
It is clear that if $B^-(u)=\lambda uP(u)$ the bracket vanishes. Conversely, at $u=\pm v_k$ the second
term vanishes, since $P(\pm v_k)=0$, so that
\be
(\pm v_k+c)B^-(\pm v_k)P(\pm v_k+c)=0\Rightarrow B^-(\pm v_k)=0
\ee
for generic $\bar v$. Also, since $U(-c)=U(0)=0$, $B^-(0)=0$. Therefore, $B^-$ has the form
$B^-(u)=uP(u)R(u)$, with $R$ an even polynomial. The bracket in (\ref{auxomega}) becomes
\be
u(u+c)P(u)P(u+c)\Big[R(u)-R(u+c)\Big]\,,
\ee
which vanishes if and only if $R(u)=R(u+c)$. This condition can only be fulfilled by a constant $R$,
since a non-constant polynomial cannot be periodic. Therefore, $R=\lambda$ and $B^-(u)=\lambda uP(u)$.
Finally, comparing the coefficients of $u^{2\ell+1}$ in $B^-(u)=\lambda uP(u)$, using (\ref{Bcomb}) and
$P(u)=\sum_{\ell=0}^n(-1)^{n-\ell}\mathfrak{e}_{n-\ell}(v_1^2,\dots,v_n^2)u^{2\ell}$, gives (\ref{betasystem}).
\end{proof}

Note the parallelism between the two cases: the zeros of $P(u)$ allow us to factor out $P(u)$, and the
vanishing of $\Omega^\pm(u)$ reduces to a functional equation for an even polynomial $R(u)$. For
$\Omega^-$, this equation states that $R$ is periodic, and therefore constant, while for $\Omega^+$ it
involves the additional factors $p+ru$ and $p-r(u+c)$, which only allow $R=0$. The consequences for
the determinants are the following.
\begin{lemma}\label{lem1}
$\det_{m+1}(\Omega^+)=0$ and $\rank(\Omega^+)=m$, for any $m$ and $n$.
\end{lemma}
\begin{proof}
We choose $\mathcal{W}_{m+1}=1$ as the last element of the basis $\{\mathcal{W}_a\}$, that is,
$C_{m+1,b}=\delta_{b,0}$. By Lemma~\ref{lemA}, the linear combination (\ref{combomega}) vanishes if and only if
the coefficients $d_b=\sum_{a=1}^{m+1}\alpha_aC_{ab}$ of $\sum_{a=1}^{m+1}\alpha_a\mathcal{W}_a$, given by
(\ref{WtoWa}), satisfy $d_b=0$ for $b=1,\dots,m$, while $d_0=\lambda$ is arbitrary, that is, if and only if
\be
\sum_{a=1}^{m}\alpha_aC_{ab}+(\alpha_{m+1}-\lambda)\,\delta_{b,0}=0,\qquad b=0,\dots,m.
\ee
Since $\delta_{b,0}=C_{m+1,b}$, this states that the vector $(\alpha_1,\dots,\alpha_m,\alpha_{m+1}-\lambda)$
multiplied by $C$ vanishes and, since $\det C\neq0$, it implies $\alpha_a=0$ for $a=1,\dots,m$, while
$\alpha_{m+1}=\lambda$ remains arbitrary. Therefore, the vanishing linear combinations are exactly the
multiples of the last row of $\Omega^+$. In particular, the last row vanishes, so that
$\det_{m+1}(\Omega^+)=0$, and the first $m$ rows are linearly independent, so that $\rank(\Omega^+)=m$.
\end{proof}

\begin{lemma}\label{lem2}
For $n\leq m$, $\det_{m+1}(\Omega^-)=0$ and $\rank(\Omega^-)=m$.
\end{lemma}
\begin{proof}
For $n\leq m$, (\ref{betasystem}) gives $m+1$ equations for the coefficients $\{d_0,\dots,d_m\}$. The solution
of the system is unique for each $\lambda$, since the coefficient matrix $\beta_{b\ell}$ is lower
triangular with diagonal entries $\beta_{bb}=2r\neq0$, so that $\det(\beta_{b\ell})\neq 0$.
In particular, solving the system from $\ell=m$ downwards, we find $d_b^{(\lambda)}=0$ for $b=n+1,\dots,m$ and
$d_n^{(\lambda)}=\lambda/(2r)$. Moreover, by linearity, $d_b^{(\lambda)}=\lambda\,d_b^{(1)}$. We then choose the
non-zero polynomial $\mathcal{W}_{m+1}=\sum_{b=0}^n d_b^{(1)}U^b$ as the last element of the basis
$\{\mathcal{W}_a\}$, that is, $C_{m+1,b}=d_b^{(1)}$ for $b=0,\dots,m$. By Lemma~\ref{lemB}, the linear
combination (\ref{combomega}) vanishes if and only if the coefficients $d_b=\sum_{a=1}^{m+1}\alpha_aC_{ab}$ of
$\sum_{a=1}^{m+1}\alpha_a\mathcal{W}_a$, given by (\ref{WtoWa}), satisfy (\ref{betasystem}) for some $\lambda$,
that is,
\be
\sum_{a=1}^{m}\alpha_aC_{ab}+(\alpha_{m+1}-\lambda)\,d_b^{(1)}=0,\qquad b=0,\dots,m.
\ee
Since $d_b^{(1)}=C_{m+1,b}$ and $\det C\neq0$, this implies $\alpha_a=0$ for $a=1,\dots,m$, while
$\alpha_{m+1}=\lambda$ remains arbitrary. Therefore, the vanishing linear combinations are exactly the
multiples of the last row of $\Omega^-$. In particular, the last row vanishes, so that
$\det_{m+1}(\Omega^-)=0$, and the first $m$ rows are linearly independent, so that $\rank(\Omega^-)=m$.
\end{proof}
\begin{lemma}\label{lem3}
For $n>m$, $\det_{m+1}(\Omega^-)\neq0$ for generic $\tilde u$.
\end{lemma}
\begin{proof}
By Lemma~\ref{lemB}, the linear combination (\ref{combomega}) vanishes if and only if the coefficients
$d_b=\sum_{a=1}^{m+1}\alpha_aC_{ab}$ of $\sum_{a=1}^{m+1}\alpha_a\mathcal{W}_a$, given by (\ref{WtoWa}), satisfy
(\ref{betasystem}) for some $\lambda$. For $n>m$, the left-hand side of the equation for $\ell=n$ vanishes,
since $\beta_{b\ell}=0$ for $\ell>b$, so that $\lambda=0$, since $\mathfrak{e}_0=1$. The equations for
$\ell=0,\dots,m$ then form a homogeneous system for $\{d_0,\dots,d_m\}$ with $\det(\beta_{b\ell})\neq0$,
implying $d_b=0$ for all $b$, that is,
\be
\sum_{a=1}^{m+1}\alpha_aC_{ab}=0,\qquad b=0,\dots,m.
\ee
Since $\det C\neq0$, this implies $\alpha_a=0$ for all $a$. Therefore, the only vanishing linear
combination is the trivial one, the rows $\Omega^-_a(u)$ are linearly independent as functions of $u$, and
$\det_{m+1}(\Omega^-)\neq0$ for generic $\tilde u$.
\end{proof}

The previous lemmas show that the linear systems (\ref{LS}) admit non-trivial solutions for $\bra{S^+}$,
for any $m$ and $n$, and for $\bra{S^-}$ when $n\leq m$, and that in these cases $\rank(\Omega^\pm)=m$.
Since the transformation $\Omega^\pm=WM^\pm D$ only involves invertible matrices, these solutions can be
obtained from the solutions of the transformed system $\sum_i\Omega^\pm_{ai}T_i=0$, with $X_i=D_{ii}T_i$.
Moreover, the explicit form of $\Omega^\pm_{a,j}$, whose $j$-th column only depends on $u_j$, together
with the fact that $Z^\pm_m(\tilde u_i)$ cannot depend on $u_i$, allows one to fix the solution up to a
constant, as stated in the following proposition. 

\begin{prop}\label{propminors}
Consider $\bra{S^+}$ for any $m$ and $n$, or $\bra{S^-}$ for $n\leq m$, and choose the basis such that
$\mathcal{W}_{m+1}$ produces the vanishing row of $\Omega^\pm$, as in Lemmas~\ref{lem1} and~\ref{lem2}. Then
\be\label{Zminors}
Z^\pm_m(\tilde u_i) = C^{\pm} \frac{\det_m{\left[\check{\Omega}_{(i)}^{\pm}\right]}}
{\Delta(\tilde u_i)},\quad i=1,\dots,m+1,
\ee
where $\check{\Omega}_{(i)}^\pm$ is the $m\times m$ matrix obtained from $\Omega^\pm$ by removing the
last row and the column $i$, and $C^{\pm}$ does not depend on $\tilde u$.
\end{prop}
\begin{proof}
By Lemmas~\ref{lem1} and~\ref{lem2}, $\rank(\Omega^\pm)=m$, so that removing the vanishing row leaves $m$
independent rows. In this case, the solution of the linear system $\sum_{i}\Omega^{\pm}_{ai}T_i=0$ is
given, up to a common factor to all $T_i$, by
\be
T_i = (-1)^i\det_m{\left[\check{\Omega}_{(i)}^{\pm}\right]}.
\ee
Note that $T_i$ does not depend on $u_i$. The solution of the original linear systems (\ref{LS}) is then
$X_i^\pm=\chi D_{ii}T_i$, where $\chi$ may depend on all variables $\tilde u$. Since
\be
D_{ii}=Q(u_i,\tilde u_i)=(-1)^{i+1}\frac{\Delta(\tilde u)}{\Delta(\tilde u_i)},
\ee
the requirement that $X^\pm_i=Z^\pm_m(\tilde u_i)$ does not depend on $u_i$, for all $i$, fixes
$\chi=C^\pm/\Delta(\tilde u)$. The sign $(-1)^i(-1)^{i+1}=-1$ is absorbed in $C^{\pm}$.
\end{proof}

\begin{cor}\label{corzero}
For $n>m$, $Z^-_m(\bar u)=0$.
\end{cor}
\begin{proof}
For $n>m$, Lemma~\ref{lem3} gives $\det_{m+1}(\Omega^-)\neq0$, hence $\det_{m+1}(M^-)\neq0$, for generic
$\tilde u$. In this case, the linear system (\ref{LS}) only has the trivial solution $X^-_{m+1}=Z^-_m(\bar u)=0$.
\end{proof}

\subsection{Basis choice}

Now, we use the freedom in the choice of the polynomials $\mathcal{W}_a$ to simplify the minors. While
the entries of $\check{\Omega}^\pm_{(i)}$ depend on the choice of the polynomials $\mathcal{W}_a$, the
minors depend on it only through an overall factor. Indeed, replacing the polynomials $\mathcal{W}_a$,
$a=1,\dots,m$, by linear combinations $\sum_{b=1}^m G_{ab}\mathcal{W}_b$, with $\det G\neq0$, multiplies
all the minors $\det_m[\check{\Omega}^\pm_{(i)}]$ by the same factor $\det G$, which can be absorbed in
$C^\pm$. Different choices of basis therefore lead to equivalent determinant representations, as
discussed in \cite{Minin2023} for the domain wall case. In particular,  \cite{Minin2023} shows that the choice of the monomial basis leads to
the Kostov representation \cite{Kostov2012a,Kostov2012b}, while the choice of a Lagrange basis with
respect to the inhomogeneities leads to the Izergin--Korepin representation
\cite{Korepin1982,Izergin1987,Izergin1992}. In the following, the analogues of these two choices are
considered. The monomial basis $\{1,U,\dots,U^m\}$ leads to a representation valid for $\bra{S^+}$ for
any $m$ and $n$, given by a ratio of a determinant of monomials evaluated at the shifted points
$U(u_j-c)$, $U(u_j)$, $U(u_j+c)$, and a Vandermonde determinant, which is of Kostov type. A basis of
Lagrange type with respect to the points $U(\pm v_k)$ leads instead, for $n\leq m$, to a more compact
determinant of Tsuchiya \cite{Tsuchiya1998} or modified Tsuchiya type, in analogy with the
Izergin--Korepin formula and its generalizations to rectangular lattices \cite{Foda2012,FoZa16,BPS2024,CoBe2025}.

Before discussing these choices, let us note that the minor $\det_m[\check\Omega^\pm_{(i)}]$ only depends on the
variables $\tilde u_i$. It is then convenient to relabel these $m$ variables as
$\bar u=\{u_1,\dots,u_m\}$ and to introduce the $m\times m$ matrix $\check\Omega^\pm$, obtained from
$\Omega^\pm$ by removing the last row and the last column, with entries
\be\label{Omcheck}
\check\Omega^\pm_{a,j}=\Omega^\pm_a(u_j),\qquad a,j=1,\dots,m.
\ee
Proposition~\ref{propminors} then reads
\be\label{Zcheck}
Z^\pm_m(\bar u)=C^\pm\,\frac{\det_m\left[\check\Omega^\pm\right]}{\Delta(\bar u)}.
\ee
\subsubsection{Monomial basis}

Let us consider the choice $\mathcal{W}_a=U^{a}$, $a=1,\dots,m$, for the rows of $\check\Omega^\pm$ in
(\ref{Zcheck}). For $\Omega^+$, the last row is canceled by $\mathcal{W}_{m+1}=1$ and, by
Lemma~\ref{lem1}, this representation holds for any $m$ and $n$. For $\Omega^-$ and $n\leq m$, the
polynomial $\mathcal{W}_{m+1}$ that cancels the last row, obtained in the proof of Lemma~\ref{lem2}, has a
non-vanishing coefficient $C_{m+1,0}$ of $U^0$ for generic $\bar v$\footnote{For instance, for $m=n=1$,
$\mathcal{W}_2=\big(U+c p/r-v_1^2\big)/(2r)$.}, so that the monomials $U^a$, $a=1,\dots,m$, form a basis
together with $\mathcal{W}_{m+1}$.

With this choice, the entries of $\check\Omega^\pm$ are simply given by (\ref{Omega}) with
$\mathcal{W}_a=U^a$, and it is convenient to write them in terms of the vacuum eigenvalues
(\ref{LAMADp},\ref{LAMADm},\ref{LAMAD}). For $\bra{S^+}$, we have
\be\label{OMmonp}
\check\Omega^+_{a,j}=\frac{2\Lambda^+_{\mA}(u_j)}{2u_j+c}\Big(U(u_j-c)^a-U(u_j)^a\Big)
+\frac{\Lambda^+_{\mD}(u_j)}{u_j+c}\Big(U(u_j+c)^a-U(u_j)^a\Big),
\ee
while for $\bra{S^-}$,
\be\label{OMmonm}
\check\Omega^-_{a,j}=\frac{2\Lambda^+_{\mA}(u_j)}{2u_j+c}\,U(u_j-c)^a+\frac{\Lambda^+_{\mD}(u_j)}{u_j+c}\,U(u_j+c)^a
-\frac{\Lambda^-_{\mA}(u_j)+\phi(u_j)\Lambda^-_{\mD}(u_j)}{u_j+c}\,U(u_j)^a.
\ee
For $\bra{S^+}$, the shifted monomials only appear through the differences $U(u_j\mp c)^a-U(u_j)^a$,
consistently with the vanishing of the row with $a=0$, while for $\bra{S^-}$ this is not the case, and (\ref{OMmonm}) is valid only for $a=1,\dots,m$.

By (\ref{OMmonp},\ref{OMmonm}), the entry $\check\Omega^\pm_{aj}$ combines $U(u_j-c)^a$, $U(u_j)^a$ and
$U(u_j+c)^a$, with the vacuum eigenvalues as coefficients. Factoring out of each column the coefficient
of $U(u_j)^a$, the determinant in (\ref{Zcheck}) becomes the product of these coefficients times the
determinant of a matrix with entries $U(u_j)^a$ minus a combination of the shifted monomials
$U(u_j\mp c)^a$. This is the structure of the Kostov representation \cite{Kostov2012a,Kostov2012b}, see
also \cite{Minin2023},
\be
\frac{\det\big(\lambda_j^{k-1}-f(\lambda_j)(\lambda_j+1)^{k-1}\big)}{\det\big(\lambda_j^{k-1}\big)},
\ee
with $f$ a ratio of vacuum eigenvalues, where the Vandermonde determinant in the denominator corresponds
to $\Delta(\bar u)$ in (\ref{Zcheck}). Here, the role of $\lambda$ is played by $U(u)$, the shifts act on
$u$ rather than on $U$, and there are two shifted points instead of one, reflecting the double-row
structure.

Let us note that although this choice of basis does not simplify much the minors, it has the advantage of holding for
$\bra{S^+}$ for any $m$ and $n$. It is also convenient for the homogeneous limit.
\subsubsection{Lagrange-type basis}
A more compact representation, valid for $n\leq m$, is obtained by choosing the polynomials $\mathcal{W}_a$
such that the two terms in the bracket of (\ref{OMunified}) have a common factor. This is the analogue
of the Lagrange basis of \cite{Minin2023}, which leads to the Izergin--Korepin determinant in the domain
wall case.

To obtain such a representation, let us recall (\ref{OMunified}). If $B^\pm_a(u)$ is proportional to $P(u)$,
the two terms in the bracket have the common factor $P(u)P(u+c)$. The idea is then to remove from
$B^\pm_a(u)$ the factor $u^2-v_a^2$ of $P(u)$, so that the factor associated with $v_a$ in $P(u)P(u+c)$ is
canceled and, after factoring out $u_jP(u_j)P(u_j+c)$ from each column, the row $a$ only depends on $v_a$,
through a kernel $K^\pm(u_j,v_a)$ defined below.

Let us consider first the case $\bra{S^-}$. We choose the polynomials $\mathcal{W}_a$ such that
\be
B^-_a(u)=uP(u)F_a(u)\,,
\ee
with $F_a$ an even function. Then, (\ref{OMunified}) gives
\be\label{OMFm}
\Omega^-_a(u)=\frac{2}{c^{2n}}\,uP(u)P(u+c)\,\frac{F_a(u)-F_a(u+c)}{2u+c}.
\ee
Such choices are possible as long as $B^-_a$ is an odd polynomial of degree at most $2m+1$. Indeed,
comparing the coefficients of $u^{2\ell+1}$ in (\ref{Bexp}) gives a system for the coefficients
$C_{ab}$ of $\mathcal{W}_a$ with $\det(\beta_{b\ell})\neq0$, as in the proof of Lemma~\ref{lem2}. We use
three types of functions $F_a$.

First, the choice $F_a(u)=1$ gives $\Omega^-_a(u)=0$, that is, the vanishing row of Lemma~\ref{lem2}, which
we take as the last row, $a=m+1$.

Second, for the first $n$ rows, we remove from $P(u)$ the factor associated with $v_a$,
\be\label{facchoicem}
F_a(u)=\frac{1}{u^2-v_a^2}\,,\quad a=1,\dots,n\,.
\ee
Since $F_a(u)-F_a(u+c)=c(2u+c)K^-(u,v_a)$, with
\be
K^-(u,v)=\frac{1}{(u-v)(u+v+c)(u+v)(u-v+c)},
\ee
we find
\be\label{OMfacm}
\check\Omega^-_{a,j}=\frac{2}{c^{2n-1}}\,u_jP(u_j)P(u_j+c)\,K^-(u_j,v_a)\,,\quad a=1,\dots,n\,.
\ee

Third, for $m>n$, there is no inhomogeneity left to remove from $P(u)$, and the remaining rows are chosen
without poles,
\be\label{facextram}
F_a(u)=u^{2(a-n)}\,,\quad a=n+1,\dots,m\,,
\ee
for which $B^-_a$ has degree $2a+1\leq2m+1$. By (\ref{OMFm}), we find
\be\label{OMextram}
\check\Omega^-_{a,j}=\frac{2}{c^{2n}}\,u_jP(u_j)P(u_j+c)\,h^-_{a-n}(U(u_j))\,,\quad a=n+1,\dots,m\,,
\ee
where
\be
h^-_s(U(u))=\frac{u^{2s}-(u+c)^{2s}}{2u+c}
\ee
is a polynomial in $U(u)$. Indeed, the pole at $u=-c/2$ is only apparent, since $u=-c/2$ is a root of the numerator. Moreover, under $u\to-u-c$, both the numerator and the denominator change
sign, so that the quotient is a polynomial invariant under $u\to-u-c$, that is, a polynomial in $U(u)$. Its
degree is exactly $s-1$ in $U(u)$, with leading coefficient $-sc$, since the numerator is $-2sc\,u^{2s-1}$ plus lower
powers of $u$.

Finally, the polynomials $P(u)F(u)$ considered are of two kinds. The $n$ polynomials $P(u)/(u^2-v_a^2)$ are,
up to constant factors, the Lagrange polynomials in $u^2$ with nodes $v_a^2$, so that they span the even
polynomials of degree at most $2n-2$. The polynomials $P(u)u^{2s}$, $s=0,\dots,m-n$, have distinct degrees
$2n+2s>2n-2$. All together, they are linearly independent, and so are the $B^-_a(u)=uP(u)F_a(u)$. Since each
$B^-_a$ is obtained from $\mathcal{W}_a$ by the same linear map, any relation
$\sum_a\alpha_a\mathcal{W}_a=0$ implies $\sum_a\alpha_aB^-_a=0$. Therefore, the $m+1$ polynomials
$\mathcal{W}_a$ are also linearly independent, that is, $\det C\neq0$, and they form a basis.

Now we move to the case $\bra{S^+}$. The construction is the same, with an additional factor $p+ru$. We
choose the polynomials $\mathcal{W}_a$ such that
\be
B^+_a(u)=u(p+ru)P(u)F_a(u)\,,
\ee
with $F_a$ an even function, and (\ref{OMunified}) gives
\be\label{OMFp}
\Omega^+_a(u)=\frac{2}{c^{2n}}\,uP(u)P(u+c)\,
\frac{(p+ru)F_a(u)-\big(p-r(u+c)\big)F_a(u+c)}{2u+c}.
\ee
Such a choice is possible. Let us recall that $B^+_a(u)$ is a polynomial of degree at most $2m$ in $u$, so
that $P(u)F_a(u)$ must be an even polynomial of degree at most $2(m-1)$. Indeed, by (\ref{Bexp}), we
have $B^+_a(u)=u(p+ru)E_a(u)$, with $E_a(u)=\sum_{b=1}^mC_{ab}\sum_{\ell=0}^{b-1}\gamma_{b\ell}u^{2\ell}$,
where the coefficient $C_{a0}$ of $U^0$ does not appear, consistently with $\mathcal{W}=1$ giving the
vanishing row.
Comparing the coefficients of $u^{2\ell}$, $\ell=0,\dots,m-1$, in $E_a(u)=P(u)F_a(u)$ gives a system for
$\{C_{a1},\dots,C_{am}\}$ with $\det(\gamma_{b\ell})\neq0$, as in the proof of Lemma~\ref{lemA}, so that it
has a unique solution.

For the first $n$ rows, we choose again
\be\label{facchoicep}
F_a(u)=\frac{1}{u^2-v_a^2}\,,\quad a=1,\dots,n\,,
\ee
that is
\be
B^+_a(u)=(p+ru)B^-_a(u)
\ee
In this case, the numerator in (\ref{OMFp}) is $r(2u+c)K^+(u,v_a)$, with
\be
K^+(u,v)=\frac{U(u)-v^2+c\zeta}{(u-v)(u+v+c)(u+v)(u-v+c)}
=\frac{1}{2v}\left[\frac{v+\zeta}{U(u)-U(v)}+\frac{v-\zeta}{U(u)-U(-v)}\right],
\ee
where
\be\label{zeta}
\zeta=\frac{p}{r}\,,
\ee
and we find
\be\label{OMfacp}
\check\Omega^+_{aj}=\frac{2r}{c^{2n}}\,u_jP(u_j)P(u_j+c)\,K^+(u_j,v_a)\,,\quad a=1,\dots,n\,.
\ee

For $m>n$, the remaining rows are chosen as
\be\label{facextrap}
F_a(u)=u^{2(a-n-1)}\,,\quad a=n+1,\dots,m\,,
\ee
for which $E_a=P(u)F_a(u)$ has degree $2(a-1)\leq2(m-1)$. Note that, unlike for $\bra{S^-}$, the choice $F=1$
does not give a vanishing row, since the vanishing row here is $\mathcal{W}_{m+1}=1$, for which $B^+=0$. By
(\ref{OMFp}), we find
\be\label{OMextrap}
\check\Omega^+_{aj}=\frac{2}{c^{2n}}\,u_jP(u_j)P(u_j+c)\,h^+_{a-n-1}(U(u_j))\,,\quad a=n+1,\dots,m\,,
\ee
where
\be
h^+_s(U(u))=\frac{(p+ru)u^{2s}-\big(p-r(u+c)\big)(u+c)^{2s}}{2u+c}
\ee
is a polynomial in $U(u)$, by the same argument as for $h^-_s$: the numerator vanishes at $u=-c/2$, and
both the numerator and the denominator change sign under $u\to-u-c$. Its degree is exactly $s$, with
leading coefficient $r$, since the numerator is $2r\,u^{2s+1}$ plus lower powers of $u$.

Finally, as for $\bra{S^-}$, the polynomials $E_a=P(u)F_a(u)$, $a=1,\dots,m$, are the $n$ Lagrange
polynomials $P(u)/(u^2-v_a^2)$, which span the even polynomials of degree at most $2n-2$, and the polynomials
$P(u)u^{2s}$, $s=0,\dots,m-n-1$, of distinct degrees $2n+2s>2n-2$, so that they are linearly independent.
Since each $E_a$ is obtained from $\mathcal{W}_a$ by the same linear map, which vanishes on
$\mathcal{W}_{m+1}=1$, any relation $\sum_{a=1}^{m+1}\alpha_a\mathcal{W}_a=0$ implies
$\sum_{a=1}^m\alpha_aE_a=0$, so that $\alpha_a=0$ for $a=1,\dots,m$, and then $\alpha_{m+1}=0$. Therefore,
the $m+1$ polynomials $\mathcal{W}_a$ are linearly independent, that is, $\det C\neq0$, and they form a basis.

Finally, we can summarize the results of this subsection. First, let us note that for the case $m=n$ the rows (\ref{OMfacm},\ref{OMfacp}) are all the rows of $\check\Omega^\pm$.
Then, factoring $u_jP(u_j)P(u_j+c)$ out of each column, we find
the compact expression,
\be\label{Zmn}
Z^\pm_n(\bar u)\propto\prod_{j=1}^n u_jP(u_j)P(u_j+c)\,
\frac{\det_n\left[K^\pm(u_j,v_k)\right]}{\Delta(\bar u)}.
\ee
For $\bra{S^-}$, (\ref{Zmn}) is a determinant of Tsuchiya type \cite{Tsuchiya1998}, the boundary
parameters only entering through the normalization. For $\bra{S^+}$, the boundary parameters also enter
the kernel, through $\zeta$, and for this reason we call (\ref{Zmn}) a modified Tsuchiya determinant.

For $m>n$, the additional rows (\ref{OMextram},\ref{OMextrap}) are, after factoring out
$u_jP(u_j)P(u_j+c)$, polynomials in $U(u_j)$ of degrees $0,1,\dots,m-n-1$. Since the determinant does not
change when multiples of a row are added to another one, they can be replaced by the monomials
$U(u_j)^{a-n-1}$, up to the product of their leading coefficients, and we find
\be\label{Zfinal}
Z^\pm_m(\bar u)\propto\prod_{j=1}^m u_jP(u_j)P(u_j+c)\,
\frac{\det_m\mathcal{M}^\pm}{\Delta(\bar u)},
\ee
where
\be
\mathcal{M}^\pm_{kj}=K^\pm(u_j,v_k),\quad k=1,\dots,n,\qquad
\mathcal{M}^\pm_{kj}=U(u_j)^{k-n-1},\quad k=n+1,\dots,m.
\ee

The additional rows $U(u_j)^{s}$ account for the rectangular shape of the lattice, similarly to
\cite{Foda2012,FoZa16,CoBe2025}. They can also be understood as limits of the rows (\ref{OMfacm},\ref{OMfacp}):
for $v_a\to\infty$, the row $a$, which does not contain the factor associated with $v_a$, becomes,
after normalization, a row without poles of the problem with $n-1$ columns. This is the determinant
counterpart of the removal of a column discussed below.

\subsubsection{Sum over partitions}\label{secSum}

The determinants (\ref{Zmn}) and (\ref{Zfinal}) can be expanded further. The key observation is that
both kernels are sums of two Cauchy terms in the variable $U(u)$,
\be\label{Kcauchy}
K^\pm(u,v)=\sum_{\sigma=\pm1}\frac{\omega^\pm(\sigma v)}{U(u)-U(\sigma v)},\qquad
\omega^+(x)=\frac{x+\zeta}{2x},\qquad \omega^-(x)=\frac{1}{2cx},
\ee
with poles at $U(v)$ and $U(-v)$.

Let us first consider the case $m=n$. Using the form (\ref{Kcauchy}), the determinant in (\ref{Zmn}) can be
written as a sum of ordinary Cauchy determinants,
\be\label{detexp}
\det_n\left[K^\pm(u_j,v_k)\right]=\sum_{\sigma_1,\dots,\sigma_n=\pm1}\,\prod_{k=1}^n\omega^\pm(\sigma_kv_k)\,
\det_n\left[\frac{1}{U(u_j)-U(\sigma_kv_k)}\right],
\ee
which follows from the multilinearity of the determinant in its rows. Recalling (\ref{Qdouble}), the
Cauchy determinants are given by
\be\label{Cauchydet}
\det_n\left[\frac{1}{U(u_j)-U(\sigma_kv_k)}\right]
=(-1)^{\frac{n(n-1)}{2}}\frac{\Delta(\bar u)\prod_{k<l}Q(\sigma_kv_k,\sigma_lv_l)}{\prod_{j,k}Q(u_j,\sigma_kv_k)}\,.
\ee
Then, since
\be
P(u_j)P(u_j+c)=\prod_kQ(u_j,v_k)Q(u_j,-v_k)\,,
\ee
the denominator of (\ref{Cauchydet}) is canceled, and we can write
\ben\label{detsigma}
&&\prod_{j=1}^n u_jP(u_j)P(u_j+c)\,\frac{\det_n\left[K^\pm(u_j,v_k)\right]}{\Delta(\bar u)}\nonumber\\
&&\qquad=(-1)^{\frac{n(n-1)}{2}}\sum_{\sigma\in\{\pm1\}^n}\,\prod_{k=1}^n\omega^\pm(\sigma_kv_k)
\prod_{k<l}Q(\sigma_kv_k,\sigma_lv_l)
\prod_{j=1}^n u_j\prod_{k=1}^nQ(u_j,-\sigma_kv_k)\,,\nonumber\\
\een
where the dependence on $\bar u$ is now polynomial. Each term of the sum is fixed by the choice of
$\sigma_1,\dots,\sigma_n$, that is, by a partition $\bar v\Rightarrow\{\bar v_\so,\bar v_\st\}$, where
$\bar v_\so$ ($\bar v_\st$) contains the inhomogeneities with $\sigma_k=+1$ ($\sigma_k=-1$). In terms of
this partition, the products in (\ref{detsigma}) read
\ben
\prod_{k=1}^n\omega^\pm(\sigma_kv_k)&=&\omega^\pm(\bar v_\so)\,\omega^\pm(-\bar v_\st)\,,\nonumber\\
\prod_{k=1}^nQ(u_j,-\sigma_kv_k)&=&Q(u_j,-\bar v_\so)\,Q(u_j,\bar v_\st)\,,\nonumber\\
\prod_{k<l}Q(\sigma_kv_k,\sigma_lv_l)&=&\prod_{k<l}(v_k^2-v_l^2)\,\mathcal{F}(\bar v_\so,\bar v_\st)\,,
\een
where, in the last line, we have factored out the product $\prod_{k<l}(v_k^2-v_l^2)$, which is common to
all the terms, so that
\be\label{Fdef}
\mathcal{F}(\bar v_\so,\bar v_\st)=\prod_{\substack{v_k,v_l\in\bar v_\so\\k<l}}\frac{v_k+v_l+c}{v_k+v_l}
\prod_{\substack{v_k,v_l\in\bar v_\st\\k<l}}\frac{v_k+v_l-c}{v_k+v_l}
\prod_{\substack{v_k\in\bar v_\so\\v_l\in\bar v_\st}}\frac{v_k-v_l+c}{v_k-v_l}\,.
\ee
Therefore, up to the factor $(-1)^{\frac{n(n-1)}{2}}\prod_{k<l}(v_k^2-v_l^2)$, the right-hand side of
(\ref{detsigma}) is $\prod_ju_j\,\mathcal{S}^\pm(\bar u|\bar v)$, with
\be\label{Spm}
\mathcal{S}^\pm(\bar u|\bar v)=\sum_{\bar v\Rightarrow\{\bar v_\so,\bar v_\st\}}
\omega^\pm(\bar v_\so)\,\omega^\pm(-\bar v_\st)\,\mathcal{F}(\bar v_\so,\bar v_\st)
\prod_{j=1}^{\#\bar u}Q(u_j,-\bar v_\so)\,Q(u_j,\bar v_\st).
\ee

For $m>n$, the same argument applies to (\ref{Zfinal}). The only difference is that the Cauchy
determinants are replaced by mixed Cauchy--Vandermonde determinants, with rows
$1/(U(u_j)-U(\sigma_kv_k))$, $k=1,\dots,n$, and $U(u_j)^s$, $s=0,\dots,m-n-1$. They are given by the same
formula (\ref{Cauchydet}), now with $\Delta(\bar u)$ for $m$ variables and the sign $(-1)^{\frac{m(m-1)}{2}}$.
All together, for $n\leq m$, we find
\be\label{detsum}
\prod_{j=1}^m u_jP(u_j)P(u_j+c)\,\frac{\det_m\mathcal{M}^\pm}{\Delta(\bar u)}
=(-1)^{\frac{m(m-1)}{2}}\prod_{1\leq k<l\leq n}(v_k^2-v_l^2)\prod_{j=1}^m u_j\,\mathcal{S}^\pm(\bar u|\bar v).
\ee
The sum (\ref{Spm}) is similar to the sum over partitions of the modified Izergin determinant \cite{BPS2024}.
We can now express the partition function in terms of this sum.

\begin{prop}\label{propsum}
For $n\leq m$,
\be\label{Zpart}
Z^\pm_m(\bar u)=C^\pm_m\prod_{j=1}^m u_j\,\mathcal{S}^\pm(\bar u|\bar v),
\ee
where $C^\pm_m$ does not depend on $\bar u$.
\end{prop}

\begin{proof}
It follows from (\ref{Zfinal}), which reduces to (\ref{Zmn}) for $m=n$, together with (\ref{detsum}), where
the $\bar u$-independent factors are absorbed in $C^\pm_m$.
\end{proof}

\subsubsection{Limits and the case $n>m$}

Proposition~\ref{propsum} only covers the case $n\leq m$. To reach $n>m$, we use, as in the twisted case
\cite{BPS2024}, the fact that appropriate limits of the spectral parameters remove a double row or a
column of the lattice.

Let us first consider the limit $u_m\to\infty$, which removes the double row associated with $u_m$. Since
\be
R_{ab}(u)=\frac{u}{c}\Big(1+\frac{c}{u}P_{ab}\Big),
\ee
the double-row monodromy matrix (\ref{eqB}) and the modified creation operator behave as
\be
K_a(u)\simeq\frac{u^{2n+1}}{c^{2n}}\,M^-_a,\qquad
\bar{\mB}(u)\simeq u^{2n+1}\,\frac{\bra{w}M^-\ket{e}}{c^{2n}},\qquad u\to\infty.
\ee
Therefore,
\be\label{limu}
Z^\pm_m(\bar u)\simeq u_m^{2n+1}\,\frac{\bra{w}M^-\ket{e}}{c^{2n}}\,Z^\pm_{m-1}(\bar u_m),
\qquad u_m\to\infty,
\ee
where, as in (\ref{Zpart}), $Z^\pm_m(\bar u)$ does not include the factor $\prod_j(u_j+c)$ coming from $K^+$.

The sum (\ref{Spm}) behaves in the same way, since $Q(u_m,\pm v_k)\simeq U(u_m)\simeq u_m^2$, that is,
\be\label{limS}
\prod_{j=1}^m u_j\,\mathcal{S}^\pm(\bar u|\bar v)\simeq u_m^{2n+1}\prod_{j=1}^{m-1} u_j\,
\mathcal{S}^\pm(\bar u_m|\bar v),\qquad u_m\to\infty.
\ee
Inserting (\ref{Zpart}) in (\ref{limu}) and comparing with (\ref{limS}), we obtain
\be\label{Zmminus1}
Z^\pm_{m-1}(\bar u_m)=\frac{c^{2n}}{\bra{w}M^-\ket{e}}\,C^\pm_m\prod_{j=1}^{m-1} u_j\,
\mathcal{S}^\pm(\bar u_m|\bar v),
\ee
which means that, whenever (\ref{Zpart}) holds for $m$ and $n$, it also holds for $m-1$ and $n$, with the
constant
\be
C^\pm_{m-1}=\frac{c^{2n}}{\bra{w}M^-\ket{e}}\,C^\pm_m.
\ee
Since Proposition~\ref{propsum} gives (\ref{Zpart}) for $m\geq n$, starting from $m=n$ and removing $n-m$
double rows, we conclude that (\ref{Zpart}) holds for any $m$ and $n$. Iterating the relation between the
constants down to $m=0$, we find
\be\label{Crec}
C^\pm_m=\left(\frac{\bra{w}M^-\ket{e}}{c^{2n}}\right)^mC^\pm_0,
\ee
where $C^\pm_0$, the constant for $m=0$, only depends on $\bar v$. We summarize these results in the
following proposition.

\begin{prop}\label{propall}
For any $m$ and $n$,
\be\label{Zall}
Z^\pm_m(\bar u)=\left(\frac{\bra{w}M^-\ket{e}}{c^{2n}}\right)^mC^\pm_0\prod_{j=1}^m u_j\,
\mathcal{S}^\pm(\bar u|\bar v),
\ee
where $C^\pm_0$ only depends on $\bar v$. Moreover, $\mathcal{S}^-(\bar u|\bar v)=0$ for $n>m$.
\end{prop}
\begin{proof}
For $n\leq m$, (\ref{Zall}) follows from Proposition~\ref{propsum}, together with (\ref{Crec}). For $n>m$, it
follows from (\ref{Zmminus1}), starting from $m=n$ and removing $n-m$ double rows. For $\bra{S^-}$ and $m=n$,
the left-hand side of (\ref{Zmminus1}) vanishes by Corollary~\ref{corzero}, while $C^-_n\neq0$, since
$Z^-_n(\bar u)$ does not vanish identically, so that
$\mathcal{S}^-(\bar u_n|\bar v)=0$. Moreover, by (\ref{limS}), $\mathcal{S}^-$ with $m-1$ variables is the leading
coefficient of $\mathcal{S}^-$ with $m$ variables, so that $\mathcal{S}^-(\bar u|\bar v)=0$ for any $n>m$.
\end{proof}

In particular, (\ref{Zall}) gives an explicit formula for $\bra{S^+}$ when $n>m$. For $\bra{S^-}$ and $n>m$,
instead, both sides of (\ref{Zall}) vanish, in agreement with Corollary~\ref{corzero}, and the constants $C^-_m$
are not determined. In this case, (\ref{Crec}) is only meaningful for $m\geq n$, and it defines $C^-_0$ from
these cases.

Similarly, the limit $v_n\to\infty$ removes a column. The R-matrices of the column $n$ read
\be\label{Rvlarge}
R_{an}(u\pm v_n)=\pm\frac{v_n}{c}\Big(1\pm\frac{u+cP_{an}}{v_n}\Big),
\ee
so that, at leading order, $R_{an}(u\pm v_n)\simeq\pm v_n/c$. In (\ref{eqB}), the R-matrices of the column
$n$ appear next to $K^-_a(u)$, and, by (\ref{Rvlarge}),
\be
R_{an}(u-v_n)K^-_a(u)R_{an}(u+v_n)\simeq-\frac{v_n^2}{c^2}\Big[K^-_a(u)+\frac{c}{v_n}
\big(K^-_a(u)P_{an}-P_{an}K^-_a(u)\big)\Big].
\ee
Using the expression for $K^-_a(u)$ given in (\ref{Kmexp}) and $P_{an}M^-_a=M^-_nP_{an}$, the commutator is
given by,
\be
K^-_a(u)P_{an}-P_{an}K^-_a(u)=u\big(M^-_a-M^-_n\big)P_{an}.
\ee
Therefore, the double-row monodromy matrix (\ref{eqB}) behaves as
\be\label{Kvlarge}
K_a(u)\simeq-\frac{v_n^2}{c^2}\Big[K'_a(u)+\frac{c}{v_n}\,T'_a(u)\,u\big(M^-_a-M^-_n\big)P_{an}\,\hat T'_a(u)\Big],
\qquad v_n\to\infty,
\ee
where $T'_a$ and $\hat T'_a$ do not contain the column $n$, and $K'_a(u)=T'_a(u)K^-_a(u)\hat T'_a(u)$ is the
double-row monodromy matrix of the lattice without the column $n$.  From (\ref{Kvlarge}) we find that the modified creation operator behaves as
\be\label{Bvlarge}
\bar{\mB}(u)\simeq-\frac{v_n^2}{c^2}\Big[\bar{\mB}'(u)+\frac{c}{v_n}\,
\bra{w}T'_a(u)\,u\big(M^-_a-M^-_n\big)P_{an}\,\hat T'_a(u)\ket{e}\Big],\qquad v_n\to\infty,
\ee
where $\bar{\mB}'(u)=\bra{w}K'_a(u)\ket{e}$ is the modified creation operator of the lattice without the
column $n$, which acts trivially on the site $n$. Therefore, at leading order, the column $n$ decouples:
each double row gives the factor $-v_n^2/c^2$, and, since the wall states factorize as
\be\label{auxstates}
\bra{S^\pm}=\bra{S^\pm}'\otimes\bra{g(\pm r)}_n, \quad
\ket{N}=\ket{N}'\otimes\ket{g(r)}_n\,,
\ee
the site $n$ only gives the scalar $\langle g(\pm r)|g(r)\rangle$. We find
\be\label{Zvlarge}
Z^\pm_m(\bar u)\simeq\left(-\frac{v_n^2}{c^2}\right)^m\langle g(\pm r)|g(r)\rangle\,
Z^\pm_m(\bar u)\big|_{\bar v\to\bar v_n},\qquad v_n\to\infty.
\ee
For $\bra{S^+}$, using $\langle g(r)|g(r)\rangle=1$, we have
\be\label{limv}
Z^+_m(\bar u)\simeq\left(-\frac{v_n^2}{c^2}\right)^mZ^+_m(\bar u)\big|_{\bar v\to\bar v_n},
\qquad v_n\to\infty.
\ee
The sum (\ref{Spm}) has the same behavior. Indeed, $\omega^+(\pm v_n)\to1/2$, the factors in (\ref{Fdef})
involving $v_n$ tend to one, and $Q(u_j,\pm v_n)\simeq-v_n^2$. Since each partition of $\bar v_n$ appears twice,
with $v_n\in\bar v_\so$ or $v_n\in\bar v_\st$, we find
\be\label{limvS}
\mathcal{S}^+(\bar u|\bar v)\simeq(-v_n^2)^m\,\mathcal{S}^+(\bar u|\bar v_n),\qquad v_n\to\infty.
\ee
Comparing (\ref{limv}) and (\ref{limvS}), and using Proposition~\ref{propall}, we find
$C^+_0(\bar v)\simeq C^+_0(\bar v_n)$ for $v_n\to\infty$, consistently with $C^+_0=1$ found below.

For $\bra{S^-}$, instead, the leading term (\ref{Zvlarge}) vanishes, since $\langle g(-r)|g(r)\rangle=0$, and
the behavior of $Z^-_m(\bar u)$ is given by the next order, which is derived in Appendix~\ref{appZminf} and
used in the next subsection. The sum (\ref{Spm}) has the same property. Indeed, since
\be
\omega^-(\pm v_n)=\pm\frac{1}{2cv_n},
\ee
the leading terms of (\ref{Spm}) cancel between $v_n\in\bar v_\so$ and $v_n\in\bar v_\st$, and the next ones give
\be\label{Sminf}
\mathcal{S}^-(\bar u|\bar v)\simeq-(m-n+1)\left(-v_n^2\right)^mv_n^{-2}\,\mathcal{S}^-(\bar u|\bar v_n),
\qquad v_n\to\infty.
\ee

\subsection{Normalization}\label{secNorm}

It remains to fix $C^\pm_0$ in Proposition~\ref{propall}. For $m=0$, there are no double rows, and the partition
function (\ref{Zscalar}) reduces to the overlap of the wall states,
\be
Z^\pm_0=\langle S^\pm|N\rangle=\langle g(\pm r)|g(r)\rangle^n,
\ee
that is, $Z^+_0=1$ and $Z^-_0=0$. On the other hand, for $m=0$ there are no factors $Q(u_j,\cdot)$ in
(\ref{Spm}), and
\be\label{S0}
\mathcal{S}^+(\varnothing|\bar v)=1,\qquad \mathcal{S}^-(\varnothing|\bar v)=0.
\ee
The second relation was already obtained in Proposition~\ref{propall}. For the first one, the case $n=1$
follows from
\be
\mathcal{S}^+(\varnothing|v)=\omega^+(v)+\omega^+(-v)=\frac{v+\zeta}{2v}+\frac{v-\zeta}{2v}=1.
\ee
For $n>1$, $\mathcal{S}^+(\varnothing|\bar v)$ is a polynomial in $v_n$ which, by (\ref{limvS}) with $m=0$,
tends to $\mathcal{S}^+(\varnothing|\bar v_n)$ for $v_n\to\infty$. A polynomial with a finite limit at infinity
is a constant, so that $\mathcal{S}^+(\varnothing|\bar v)=\mathcal{S}^+(\varnothing|\bar v_n)$, and, by induction on
$n$, $\mathcal{S}^+(\varnothing|\bar v)=1$. Taking $m=0$ in (\ref{Zall}), we find
\be
1=Z^+_0=C^+_0\,\mathcal{S}^+(\varnothing|\bar v)=C^+_0,
\ee
that is,
\be
C^+_0=1\,.
\ee

For $\bra{S^-}$, the case $m=0$ gives no information, since both sides vanish. Instead, we fix $C^-_0$ by
induction on $n$, studying the dependence on $v_n$ for $n\leq m$. For $n=1$, since $C^-_0$ does not depend on
$m$, it is enough to consider $m=1$, for which a simple calculation gives
\be
Z^-_1(u)=\frac{\langle w|g(r)\rangle\langle g(-r)|e\rangle}{c}\Big[(u-v_1)(p+ru)+(u+v_1)(p-ru)\Big]
=\frac{\bra{w}M^-\ket{e}}{c}\,\kappa\,(\zeta-v_1)\,u,
\ee
where $\zeta$ is given in (\ref{zeta}), and we used $\bra{w}M^-\ket{e}=2r\langle w|g(r)\rangle\langle g(r)|e\rangle$,
which follows from $\langle w|e\rangle=0$ (see Appendix~\ref{appZminf}), and
\be
\kappa=\frac{\langle g(-r)|e\rangle}{\langle g(r)|e\rangle}.
\ee
Since $\mathcal{S}^-(u|v_1)=1$, Proposition~\ref{propall} gives $C^-_0(v_1)=c\kappa(\zeta-v_1)$. For $n\geq2$, we
assume, as induction hypothesis, that
\be\label{indhyp}
C^-_0(\bar v_n)=\prod_{k=1}^{n-1}c\,\kappa\,(\zeta-v_k),
\ee
and we use three properties of the dependence on $v_n$.

The first one is the behavior for large $v_n$. As shown in Appendix~\ref{appZminf}, using the induction
hypothesis, we have
\be\label{Zminf}
Z^-_m(\bar u)\simeq\left(-\frac{v_n^2}{c^2}\right)^m\frac{c}{v_n}\,(m-n+1)\,\kappa\,
Z^-_m(\bar u)|_{\bar v\to\bar v_n},\qquad v_n\to\infty.
\ee
Inserting (\ref{Zall}) on both sides, and using (\ref{Sminf}), the factor $m-n+1$, which does not vanish for
$n\leq m$, cancels, and we find
\be\label{C0inf}
C^-_0(\bar v)\simeq-c\kappa v_n\,C^-_0(\bar v_n),\qquad v_n\to\infty.
\ee

The second property concerns the roots in $v_n$. For fixed $\bar u$, $Z^-_m(\bar u)$ is a polynomial in
$v_n$, since $v_n$ only enters the $2m$ R-matrices $R_{an}(u_j\pm v_n)$, which are linear in $v_n$. By
(\ref{Zvlarge}), the coefficient of $v_n^{2m}$ vanishes, while, by (\ref{Zminf}), the coefficient of
$v_n^{2m-1}$ does not, so that $Z^-_m(\bar u)$ has degree $2m-1$ in $v_n$, while, by (\ref{Sminf}),
$\mathcal{S}^-(\bar u|\bar v)$ has degree $2m-2$. By (\ref{Zall}),
\be
C^-_0(\bar v)=\left(\frac{c^{2n}}{\bra{w}M^-\ket{e}}\right)^m\frac{Z^-_m(\bar u)}{\prod_ju_j\,\mathcal{S}^-(\bar u|\bar v)}
\ee
does not depend on $\bar u$, while the roots of $\mathcal{S}^-(\bar u|\bar v)$ in $v_n$ do. Therefore, each root of
the denominator is also a root of the numerator, and cancels, so that only one root of $Z^-_m(\bar u)$
remains, and $C^-_0$ is a polynomial of degree one in $v_n$.

The third property identifies the remaining root. Since the operators $\bar{\mB}(u_j)$ commute, we can place $\bar{\mB}(u_m)$ at the right of the product in
(\ref{Zscalar}), so that it acts first on $\ket{N}$. For $u_m=-v_n$, the R-matrix of the column $n$ next to $K^-_a(u_m)$ in
(\ref{eqB}) becomes a permutation,
\be
R_{an}(u_m+v_n)=R_{an}(0)=P_{an},\qquad K^-_a(u_m)P_{an}=P_{an}K^-_n(u_m).
\ee
The matrix $K^-_n(u_m)$ commutes with the remaining R-matrices of $\hat T_a$, which do not act on the site $n$,
so that it acts directly on the state of the column $n$ in $\ket{N}$,
\be
K^-_n(-v_n)\ket{g(r)}_n=(p-rv_n)\ket{g(r)}_n=r(\zeta-v_n)\ket{g(r)}_n.
\ee
Therefore, for $u_m=-v_n$, the numerator $Z^-_m(\bar u)$ vanishes at $v_n=\zeta$. On the other hand, the
denominator does not, since, for $u_m=-v_n$, the terms of (\ref{Spm}) with $v_n\in\bar v_\so$ vanish, as they
contain $Q(u_m,-v_n)=0$, while the other ones give
\be
\mathcal{S}^-(\bar u|\bar v)\big|_{u_m=-v_n}=\prod_{j=1}^{m-1}Q(u_j,v_n)\prod_{k=1}^{n-1}(v_k-v_n+c)(c-v_k-v_n)\,
\mathcal{S}^-(\bar u_m|\bar v_n),
\ee
which does not vanish for $v_n=\zeta$. Since $C^-_0$ does not depend on $\bar u$, its root is $v_n=\zeta$.

Therefore, $C^-_0$ is proportional to $\zeta-v_n$, and, by (\ref{C0inf}), the proportionality factor is
$c\kappa\,C^-_0(\bar v_n)$, that is,
\be
C^-_0(\bar v)=c\kappa(\zeta-v_n)\,C^-_0(\bar v_n)=\prod_{k=1}^nc\,\kappa\,(\zeta-v_k),
\ee
where we used the induction hypothesis (\ref{indhyp}). All together, by Proposition~\ref{propall}, we find
\be\label{Cpm}
C^+_m=\left(\frac{\bra{w}M^-\ket{e}}{c^{2n}}\right)^m,\qquad
C^-_m=C^+_m\prod_{k=1}^n c\,\kappa\,(\zeta-v_k).
\ee

Let us illustrate these results in the simplest cases, combining (\ref{Zall}) and (\ref{Cpm}) with the sums
$\mathcal{S}^\pm$ computed from (\ref{Spm}).

\begin{example}
For $m=n=1$,
\be
Z^+_1(u)=\frac{\bra{w}M^-\ket{e}}{c^2}\,u\left(U(u)-v_1^2+c\zeta\right),\qquad
Z^-_1(u)=\frac{\bra{w}M^-\ket{e}}{c}\,\kappa\,(\zeta-v_1)\,u.
\ee
\end{example}

\begin{example}
For $m=2$ and $n=1$,
\ben
Z^+_2(u_1,u_2)&=&\left(\frac{\bra{w}M^-\ket{e}}{c^2}\right)^2u_1u_2\Big[\big(U(u_1)-v_1^2+c\zeta\big)
\big(U(u_2)-v_1^2+c\zeta\big)+c^2\big(v_1^2-\zeta^2\big)\Big],\nonumber\\
Z^-_2(u_1,u_2)&=&\left(\frac{\bra{w}M^-\ket{e}}{c^2}\right)^2c\,\kappa\,(\zeta-v_1)\,u_1u_2
\big(U(u_1)+U(u_2)-2v_1^2\big).
\een
\end{example}

\subsection{Main results}

We now collect the results of this section, namely the sum over partitions of Proposition~\ref{propall},
valid for any $m$ and $n$, the determinant (\ref{Zmn}) for $m=n$, its generalizations
(\ref{Zfinal}) for $m>n$ and to $n>m$ for $\bra{S^+}$, and the normalization (\ref{Cpm}). We
consider the rational six vertex model on the $n\times 2m$ rectangular lattice with
\begin{itemize}
\item the reflecting end $K^-(u)=p+uM^-$;
\item the dual reflecting end $K^+(u)=(u+c)\ket{e}\bra{w}$, with $\langle w|e\rangle=0$;
\item the wall states $\ket{N}=\ket{g(r)}^{\otimes n}$ and $\bra{S^\pm}=\bra{g(\pm r)}^{\otimes n}$.
\end{itemize}
In the following,
\begin{itemize}
\item $\zeta=p/r$ and $\kappa=\langle g(-r)|e\rangle/\langle g(r)|e\rangle$;
\item the partition function includes the factor $\prod_{j=1}^m(u_j+c)$ coming from $K^+$, that is,
$Z^\pm_{mn}(\bar u|\bar v)=\prod_{j=1}^m(u_j+c)\,Z^\pm_m(\bar u)$, and $u(u+c)=U(u)$;
\item the sums run over the partitions $\bar v\Rightarrow\{\bar v_\so,\bar v_\st\}$, and
$\mathcal{F}(\bar v_\so,\bar v_\st)$ is given by (\ref{Fdef}).
\end{itemize}

\begin{theorem}\label{thmplus}
For any $m$ and $n$, the partition function with the wall state $\bra{S^+}$ is given by
\ben\label{mainZp}
Z^+_{mn}(\bar u|\bar v)&=&\left(\frac{\bra{w}M^-\ket{e}}{c^{2n}}\right)^m\prod_{j=1}^m u_j(u_j+c)
\sum_{\bar v\Rightarrow\{\bar v_\so,\bar v_\st\}}\mathcal{F}(\bar v_\so,\bar v_\st)\nonumber\\
&&\times\prod_{v\in\bar v_\so}\frac{v+\zeta}{2v}\prod_{v\in\bar v_\st}\frac{v-\zeta}{2v}\nonumber\\
&&\times\prod_{j=1}^m\Big[\prod_{v\in\bar v_\so}(u_j+v)(u_j-v+c)
\prod_{v\in\bar v_\st}(u_j-v)(u_j+v+c)\Big].
\een
For $m=n$, equivalently,
\ben\label{mainZdetp}
Z^+_{nn}(\bar u|\bar v)&=&(-1)^{\frac{n(n-1)}{2}}\left(\frac{\bra{w}M^-\ket{e}}{c^{2n}}\right)^n
\prod_{j=1}^n u_j(u_j+c)\nonumber\\
&&\times\frac{\prod_{j,k=1}^n(u_j^2-v_k^2)\big((u_j+c)^2-v_k^2\big)}
{\prod_{1\leq j<l\leq n}(u_j-u_l)(u_j+u_l+c)\prod_{1\leq k<l\leq n}(v_k^2-v_l^2)}\,
\det_n\left[K^+(u_j,v_k)\right],\nonumber\\
\een
with the kernel
\be
K^+(u,v)=\frac{u(u+c)-v^2+c\zeta}{(u-v)(u+v+c)(u+v)(u-v+c)}.
\ee
More generally, for $m\geq n$,
\ben\label{mainZdetpM}
Z^+_{mn}(\bar u|\bar v)&=&(-1)^{\frac{m(m-1)}{2}}\left(\frac{\bra{w}M^-\ket{e}}{c^{2n}}\right)^m
\prod_{j=1}^m u_j(u_j+c)\nonumber\\
&&\times\frac{\prod_{j=1}^m\prod_{k=1}^n(u_j^2-v_k^2)\big((u_j+c)^2-v_k^2\big)}
{\prod_{1\leq j<l\leq m}(u_j-u_l)(u_j+u_l+c)\prod_{1\leq k<l\leq n}(v_k^2-v_l^2)}\,
\det_m\mathcal{M}^+,\nonumber\\
\een
with $\mathcal{M}^+$ given after (\ref{Zfinal}), while, for $n\geq m$,
\ben\label{mainZdetpN}
Z^+_{mn}(\bar u|\bar v)&=&(-1)^{\frac{n(n-1)}{2}}\left(\frac{\bra{w}M^-\ket{e}}{c^{2n}}\right)^m
\prod_{j=1}^m u_j(u_j+c)\nonumber\\
&&\times\frac{\prod_{j=1}^m\prod_{k=1}^n(u_j^2-v_k^2)\big((u_j+c)^2-v_k^2\big)}
{\prod_{1\leq j<l\leq m}(u_j-u_l)(u_j+u_l+c)\prod_{1\leq k<l\leq n}(v_k^2-v_l^2)}\,
\det_n\mathcal{N},\nonumber\\
\een
where
\be
\mathcal{N}_{k,s}=\mu_{s-1}(v_k),\quad s=1,\dots,n-m,\qquad
\mathcal{N}_{k,n-m+j}=K^+(u_j,v_k),\quad j=1,\dots,m,
\ee
with
\be\label{mus}
\mu_s(v)=\frac{(v+\zeta)\,U(v)^s+(v-\zeta)\,U(-v)^s}{2v}.
\ee
\end{theorem}

\begin{theorem}\label{thmminus}
For $n\leq m$, the partition function with the wall state $\bra{S^-}$ is given by
\ben\label{mainZm}
Z^-_{mn}(\bar u|\bar v)&=&\left(\frac{\bra{w}M^-\ket{e}}{c^{2n}}\right)^m\prod_{j=1}^m u_j(u_j+c)
\prod_{k=1}^n\frac{\kappa(\zeta-v_k)}{2v_k}\nonumber\\
&&\times\sum_{\bar v\Rightarrow\{\bar v_\so,\bar v_\st\}}(-1)^{\#\bar v_\st}\,
\mathcal{F}(\bar v_\so,\bar v_\st)\nonumber\\
&&\times\prod_{j=1}^m\Big[\prod_{v\in\bar v_\so}(u_j+v)(u_j-v+c)
\prod_{v\in\bar v_\st}(u_j-v)(u_j+v+c)\Big],
\een
while $Z^-_{mn}(\bar u|\bar v)=0$ for $n>m$. For $m=n$, equivalently,
\ben\label{mainZdetm}
Z^-_{nn}(\bar u|\bar v)&=&(-1)^{\frac{n(n-1)}{2}}\left(\frac{\bra{w}M^-\ket{e}}{c^{2n}}\right)^n
\prod_{k=1}^nc\,\kappa(\zeta-v_k)\prod_{j=1}^n u_j(u_j+c)\nonumber\\
&&\times\frac{\prod_{j,k=1}^n(u_j^2-v_k^2)\big((u_j+c)^2-v_k^2\big)}
{\prod_{1\leq j<l\leq n}(u_j-u_l)(u_j+u_l+c)\prod_{1\leq k<l\leq n}(v_k^2-v_l^2)}\,
\det_n\left[K^-(u_j,v_k)\right],\nonumber\\
\een
with the kernel
\be
K^-(u,v)=\frac{1}{(u-v)(u+v+c)(u+v)(u-v+c)}.
\ee
More generally, for $m\geq n$,
\ben\label{mainZdetmM}
Z^-_{mn}(\bar u|\bar v)&=&(-1)^{\frac{m(m-1)}{2}}\left(\frac{\bra{w}M^-\ket{e}}{c^{2n}}\right)^m
\prod_{k=1}^nc\,\kappa(\zeta-v_k)\prod_{j=1}^m u_j(u_j+c)\nonumber\\
&&\times\frac{\prod_{j=1}^m\prod_{k=1}^n(u_j^2-v_k^2)\big((u_j+c)^2-v_k^2\big)}
{\prod_{1\leq j<l\leq m}(u_j-u_l)(u_j+u_l+c)\prod_{1\leq k<l\leq n}(v_k^2-v_l^2)}\,
\det_m\mathcal{M}^-,\nonumber\\
\een
with $\mathcal{M}^-$ given after (\ref{Zfinal}).
\end{theorem}

For $\bra{S^-}$, (\ref{mainZdetm}) is a determinant of Tsuchiya type, the boundary parameters only entering
through the prefactor, while for $\bra{S^+}$ the kernel depends on the boundary parameters through $\zeta$,
and (\ref{mainZdetp}) is a modified Tsuchiya determinant. For $m>n$, the determinant representation
(\ref{Zfinal}) contains, in addition, the rows $U(u_j)^{s}$, $s=0,\dots,m-n-1$, which account for the
rectangular shape of the lattice, while for $\bra{S^+}$ with $n>m$ the columns $\mu_s(v_k)$ play
the same role. The determinant (\ref{mainZdetpN}) follows from (\ref{mainZdetp}) by taking
$u_n,\dots,u_{m+1}\to\infty$, using (\ref{limu}) and the expansion
\be
K^+(u,v)=\sum_{s\geq0}\mu_s(v)\,U(u)^{-s-1}\,
\ee which follows from (\ref{Kcauchy}).

\section{Conclusion}\label{secConc}

In this work, the partition function of the rational six vertex model on the $n\times 2m$ rectangular
lattice with a general integrable reflecting end was considered. The lattice is closed by a rank one
boundary matrix $K^+$ and by wall states built from the eigenvectors of $K^-$. Using the modified
algebraic Bethe ansatz, the partition function was characterized as the solution of a linear system, and
the analysis of its rank led to a representation in terms of minors, valid for any $m$ and $n$.

Two choices of basis were discussed. The monomial basis gives a representation of Kostov type, valid
for any $m$ and $n$. The Lagrange-type basis gives, for $m=n$, a modified Tsuchiya determinant for
$\bra{S^+}$ and a determinant of Tsuchiya type for $\bra{S^-}$, while for $m>n$ additional rows account
for the rectangular shape of the lattice. Expanding these determinants, the partition functions were
also written as sums over partitions, and the limits of the spectral parameters allowed one to remove
a double row or a column of the lattice, leading to explicit formulas for any $m$ and $n$, including
the normalization. In particular, the partition function vanishes for $\bra{S^-}$ when $n>m$.

Several directions remain to be investigated. The first one is the extension to the XXZ case, where the
modified algebraic Bethe ansatz is also available \cite{Belliard2015,BePi15b,ABGP15,BPS21}, and where trigonometric analogues of the
kernels $K^\pm(u,v)$ are expected. A second direction concerns higher spin representations, where the
wall states would be built from the eigenvectors of the fused $K^-$-matrix. Finally, it would be
interesting to consider higher rank models, for which a linear system approach is an open problem. The homogeneous limit and the thermodynamic limit of the formulas obtained here are also natural
problems, as studied for domain wall boundary conditions \cite{Korepin2000}, for the reflecting end with a
diagonal $K$-matrix \cite{RK15}, and for the modified rational six vertex model \cite{CoBe2025}, as well as the
computation of boundary correlation functions, such as emptiness formation probabilities
\cite{Mot24}.

\section*{Acknowledgements} 
R.A.P.~acknowledges support from the Rio Grande do Sul State Research Support Foundation (FAPERGS) and the National Council for Scientific and Technological Development (CNPq), and gratefully acknowledges the hospitality of the Institut Denis Poisson, University of Tours, where part of this work was carried out.

\section*{Declaration on the use of generative AI} We used Claude Opus 5.5 as a research assistant
for: (i) discussions on intermediate mathematical steps; (ii) numerical checks of formulas;
(iii) assistance in drafting and editing parts of the text; and (iv) generating \LaTeX{} source code
for figures. We also used {\tt Mathematica} for symbolic checks.
The research problem and the main results are due to the authors, who take full responsibility for the content of the paper.

\appendix

\section{Next order of the limit $v_n\to\infty$ for $\bra{S^-}$}\label{appZminf}
 
In this appendix, we derive (\ref{Zminf}), for $n\geq2$. By Proposition~\ref{propall} and the induction
hypothesis (\ref{indhyp}) of Section~\ref{secNorm}, the partition function of the lattice without the
column $n$ reads
\be
Z^-_m(\bar u)|_{\bar v\to\bar v_n}=\left(\frac{\bra{w}M^-\ket{e}}{c^{2n-2}}\right)^m\kappa^{n-1}
\prod_{k=1}^{n-1}c\,(\zeta-v_k)\prod_{j=1}^mu_j\,\mathcal{S}^-(\bar u|\bar v_n),
\ee
so that it depends on the boundary parameters only through $\zeta$, $\bra{w}M^-\ket{e}^m$ and
$\kappa^{n-1}$.
 
\paragraph{The term of order $1/v_n$.} Let us write (\ref{Bvlarge}) at $u=u_j$ as
$-\frac{v_n^2}{c^2}\big[A_j+\frac{c}{v_n}B_j\big]$, with
\be
A_j=\bar{\mB}'(u_j),\qquad B_j=\bra{w}T'_a(u_j)\,u_j\big(M^-_a-M^-_n\big)P_{an}\,\hat T'_a(u_j)\ket{e}.
\ee
The partition function contains the product of the $m$ operators $\bar{\mB}(u_j)$, and
\be\label{prodexp}
\prod_{j=1}^m\Big(A_j+\frac{c}{v_n}B_j\Big)=A_1\cdots A_m
+\frac{c}{v_n}\sum_{j=1}^mA_1\cdots A_{j-1}\,B_j\,A_{j+1}\cdots A_m+O\Big(\frac{1}{v_n^2}\Big).
\ee
Indeed, the terms of order $1/v_n$ are those in which exactly one factor contributes with $B_j$, and all
the other ones with $A_l$, which gives one term for each position $j$. For instance, for $m=2$,
\be
\Big(A_1+\frac{c}{v_n}B_1\Big)\Big(A_2+\frac{c}{v_n}B_2\Big)=A_1A_2+\frac{c}{v_n}\big(B_1A_2+A_1B_2\big)
+O\Big(\frac{1}{v_n^2}\Big).
\ee
In the matrix element with the wall states (\ref{auxstates}), the first term of (\ref{prodexp}) gives
$\langle g(-r)|g(r)\rangle=0$. In the $j$-th term of the sum, only $B_j$ acts on the site $n$, so that
$\bra{g(-r)}_n$ and $\ket{g(r)}_n$ can be moved through the operators $A_l$, $l\neq j$, and meet around $B_j$,
\be
\bra{S^-}A_1\cdots B_j\cdots A_m\ket{N}
=\bra{S^-}'A_1\cdots\Big(\bra{g(-r)}_n\,B_j\,\ket{g(r)}_n\Big)\cdots A_m\ket{N}'.
\ee
Since $T'_a$ and $\hat T'_a$ do not act on the site $n$, the site $n$ is contracted directly with
$(M^-_a-M^-_n)P_{an}$. Since $P_{an}$ exchanges the states of the spaces $a$ and $n$, $M^-_a$ acts on
$\ket{g(r)}$, giving $r$, while $M^-_n$ acts on $\bra{g(-r)}$, giving $-r$, so that
\be
\bra{g(-r)}_n(M^-_a-M^-_n)P_{an}\ket{g(r)}_n=2r\ket{g(r)}\bra{g(-r)}_a,
\ee
and
\be
\bra{g(-r)}_n\,B_j\,\ket{g(r)}_n=2r\,\bra{w}T'_a(u_j)\,u_j\ket{g(r)}\bra{g(-r)}_a\,\hat T'_a(u_j)\ket{e}.
\ee
This is the modified creation operator of a new double-row monodromy matrix,
\be
T'_a(u)\,u\ket{g(r)}\bra{g(-r)}_a\,\hat T'_a(u),
\ee
on the lattice without the column $n$, in which $K^-_a(u)$ is replaced by the rank one matrix
$u\ket{g(r)}\bra{g(-r)}$. All together, we find
\ben\label{Zinsert}
Z^-_m(\bar u)&\simeq&\left(-\frac{v_n^2}{c^2}\right)^m\frac{2rc}{v_n}\sum_{j=1}^m
\bra{S^-}'\,\bar{\mB}'(u_1)\cdots\bar{\mB}'(u_{j-1})\nonumber\\
&&\times\bra{w}T'_a(u_j)\,u_j\ket{g(r)}\bra{g(-r)}_a\,\hat T'_a(u_j)\ket{e}\;
\bar{\mB}'(u_{j+1})\cdots\bar{\mB}'(u_m)\ket{N}',
\een
where, in the $j$-th term, the operator $\bar{\mB}'(u_j)$ is replaced by the new one.
 
\paragraph{The sum as a derivative.} To compute this quantity, we deform the reflecting end as
\be\label{Mdef}
M^-\to M^-+\epsilon\ket{g(r)}\bra{g(-r)},
\ee
so that $K^-_a(u)=p+uM^-_a$ keeps its standard form, while the rank one matrix of (\ref{Zinsert}) is
recovered as its derivative,
\be
\frac{d}{d\epsilon}K^-_a(u)=u\ket{g(r)}\bra{g(-r)}_a.
\ee
That is, instead of replacing $K^-_a(u)$ by the rank one matrix, we keep $K^-_a(u)$ and take the derivative
with respect to $\epsilon$.

Since $T'_a$ and $\hat T'_a$ do not depend on $\epsilon$, the new operator in (\ref{Zinsert}) is the derivative
of $\bar{\mB}'(u)$,
\be
\bra{w}T'_a(u)\,u\ket{g(r)}\bra{g(-r)}_a\,\hat T'_a(u)\ket{e}=\frac{d}{d\epsilon}\bar{\mB}'(u)\Big|_{\epsilon=0}.
\ee
By the Leibniz rule,
\be
\frac{d}{d\epsilon}\Big(\bar{\mB}'(u_1)\cdots\bar{\mB}'(u_m)\Big)\Big|_{\epsilon=0}
=\sum_{j=1}^m\bar{\mB}'(u_1)\cdots\frac{d\bar{\mB}'(u_j)}{d\epsilon}\Big|_{\epsilon=0}\cdots\bar{\mB}'(u_m),
\ee
which is exactly the sum in (\ref{Zinsert}). The wall states do not depend on $\epsilon$, since
$\bra{g(-r)}$ and $\ket{g(r)}$ remain eigenvectors of the deformed matrix, as shown below. Therefore, the
derivative can be taken outside the matrix element, and we find
\be\label{Zderiv}
Z^-_m(\bar u)\simeq\left(-\frac{v_n^2}{c^2}\right)^m\frac{2rc}{v_n}\,
\frac{d}{d\epsilon}Z^-_m(\bar u)\big|_{\bar v\to\bar v_n}\Big|_{\epsilon=0},\qquad v_n\to\infty,
\ee
where the derivative is taken under the deformation (\ref{Mdef}).
 \paragraph{Computation of the derivative.} Let us write the deformation (\ref{Mdef}) as $M^-\to M^-+\epsilon X$,
with
\be
X=\ket{g(r)}\bra{g(-r)}.
\ee
Since $\langle g(-r)|g(r)\rangle=0$, we have $X\ket{g(r)}=0$ and
$\bra{g(-r)}X=0$, so that
\be
(M^-+\epsilon X)\ket{g(r)}=r\ket{g(r)},\qquad \bra{g(-r)}(M^-+\epsilon X)=-r\bra{g(-r)}.
\ee
Therefore, the deformed matrix $M^-+\epsilon X$, which is $2\times2$, has the same eigenvalues $\pm r$ as $M^-$,
so that $\zeta=p/r$ does not depend on $\epsilon$. Moreover, its eigenvectors $\ket{g(r)}$ and $\bra{g(-r)}$, and
hence the wall states $\bra{S^-}$ and $\ket{N}$ built from them, do not depend on $\epsilon$ either.

The other left eigenvector $\bra{g(r)}$ is modified. Since $\bra{g(r)}X=\bra{g(-r)}$ and
$\bra{g(-r)}X=0$, one checks that
\be
\bra{g(r)}_\epsilon=\bra{g(r)}+\frac{\epsilon}{2r}\bra{g(-r)}
\ee
satisfies
\be
\bra{g(r)}_\epsilon(M^-+\epsilon X)=r\bra{g(r)}_\epsilon,\qquad \langle g(r)|_\epsilon\,g(r)\rangle=1.
\ee
Consequently,
\be
\langle g(r)|e\rangle\to\langle g(r)|e\rangle+\frac{\epsilon}{2r}\langle g(-r)|e\rangle,\qquad
\langle g(-r)|e\rangle\to\langle g(-r)|e\rangle.
\ee

This has an effect on the boundary parameters. Let $\ket{g(-r)}$ be the eigenvector of $M^-$ with eigenvalue $-r$,
normalized by $\langle g(-r)|g(-r)\rangle=1$. Expanding
\be
\ket{e}=\ket{g(r)}\langle g(r)|e\rangle+\ket{g(-r)}\langle g(-r)|e\rangle,
\ee
the condition $\langle w|e\rangle=0$ gives
\be
\langle w|g(-r)\rangle\langle g(-r)|e\rangle=-\langle w|g(r)\rangle\langle g(r)|e\rangle,
\ee
and therefore
\be
\bra{w}M^-\ket{e}=r\langle w|g(r)\rangle\langle g(r)|e\rangle-r\langle w|g(-r)\rangle\langle g(-r)|e\rangle
=2r\,\langle w|g(r)\rangle\langle g(r)|e\rangle.
\ee
Under the deformation, $\bra{w}M^-\ket{e}$ changes by $\epsilon\bra{w}X\ket{e}$, that is,
\be
\bra{w}M^-\ket{e}\to\bra{w}M^-\ket{e}+\epsilon\langle w|g(r)\rangle\langle g(-r)|e\rangle
=\bra{w}M^-\ket{e}\Big(1+\frac{\epsilon\kappa}{2r}\Big),
\ee
where we used the previous relation and the definition of $\kappa$ in Section~\ref{secNorm}. Similarly,
since $\kappa$ is now defined with $\bra{g(r)}_\epsilon$,
\be
\kappa\to\frac{\kappa}{1+\epsilon\kappa/2r}.
\ee

The derivative can now be computed. The deformed matrix $M^-+\epsilon X$ has the same eigenvalues and the same wall states
as $M^-$, so that the formula at the beginning of this appendix also holds after the deformation, with
$\bra{w}M^-\ket{e}$ and $\kappa$ replaced by their deformed values. Therefore,
$Z^-_m(\bar u)|_{\bar v\to\bar v_n}$ depends on $\epsilon$ only through $\bra{w}M^-\ket{e}^m$ and $\kappa^{n-1}$,
whose product becomes
\be
\bra{w}M^-\ket{e}^m\kappa^{n-1}\Big(1+\frac{\epsilon\kappa}{2r}\Big)^{m}\Big(1+\frac{\epsilon\kappa}{2r}\Big)^{-(n-1)}
=\bra{w}M^-\ket{e}^m\kappa^{n-1}\Big(1+\frac{\epsilon\kappa}{2r}\Big)^{m-n+1}.
\ee
Taking the derivative at $\epsilon=0$, we find
\be
\frac{d}{d\epsilon}Z^-_m(\bar u)|_{\bar v\to\bar v_n}\Big|_{\epsilon=0}
=\frac{(m-n+1)\kappa}{2r}\,Z^-_m(\bar u)|_{\bar v\to\bar v_n}.
\ee
Inserting this in (\ref{Zderiv}), the factors $2r$ cancel, and we obtain (\ref{Zminf}).

%%%%%%%%%%%%%%%%%%%%%%%%%%%%%%%%%%%%%%%%%%%%%%%%%%%%%%%%%%

\printbibliography

%%%%%%%%%%%%%%%%%%%%%%%%%%%%%%%%%%%%%%%%%%%%%%%%%%%%%%%%%%
%%%%%%%%%%%%%%%%%%%%%%%%%%%%%%%%%%%%%%%%%%%%%%%%%%%%%%%%%%
%%%%%%%%%%%%%%%%%%%%%%%%%%%%%%%%%%%%%%%%%%%%%%%%%%%%%%%%%%

\end{document}